\documentclass{JFM-FLM_Au}
\usepackage[dvipsnames]{xcolor}
\usepackage{amssymb}
\usepackage{amsmath}
\usepackage{float}
\usepackage{tabularx}
\usepackage{physics}
\usepackage{gensymb}
\usepackage{outlines}
\usepackage{dashrule}
\usepackage{tikz}
\usepackage[noabbrev]{cleveref}
\crefname{section}{\S}{\S\S}
\crefname{equation}{}{}
\Crefname{section}{Section}{Sections}

\newcommand*\diff{\,\mathrm{d}}

\newcommand*{\ogmask}{\ensuremath{(\bar{u}u_{\text{RMS}})^2}}

\newcommand{\bsq}[1]{`{#1}'}
\newcommand{\bdq}[1]{``{#1}''}

\newcommand{\RomanNumeralCaps}[1]

\newcommand{\lt}{\ensuremath{<}}
\newcommand{\gt}{\ensuremath{>}}

\newcommand{\ii}[0]{\mathrm{i}}
\newcommand{\ee}[0]{\mathrm{e}}

\lefttitle{J.R. Beekman and others}
\righttitle{Journal of Fluid Mechanics}
\title{The axisymmetry of subsonic elliptical-jet noise examined through a resolvent lens}
\author{Jayson R. Beekman\aff{1},
  Ravee Sainia\aff{1},
  Filipe R. do Amaral\aff{2,3},
  Peter Jordan\aff{2},
  Daniel Edgington-Mitchell\aff{1}
 \and Petr\^onio A.S. Nogueira\aff{1}}

\affiliation{\aff{1}Shock Lab, Department of Mechanical and Aerospace Engineering, Monash University, Clayton VIC 3800, Australia
\aff{2}Institut Pprime, D\'epartement Fluides, Thermique et Combustion, CNRS--Universit\'e de Poitiers--ENSMA, 86360 Chasseneuil-du-Poitou, France
\aff{3}Divis\~ao de Engenharia Mec\^anica, Instituto Tecnol\'ogico de Aeron\'autica, 12228-900 S\~ao Jos\'e dos Campos, Brazil}

\corresau{Jayson R. Beekman, \email{jayson.r.beekman@gmail.com}}

\begin{document}
\maketitle

\begin{abstract}
Extant measurements of subsonic elliptical jets have found their acoustic field almost indistinguishable from those produced by circular jets. This work seeks to explain this disparity between hydrodynamic and acoustic symmetry using a novel form of the approach termed Helmholtz-Equation Acoustic Resolvent (HEAR). In HEAR the resolvent operator is used to interrogate the efficiency of the acoustic propagator as a function of both frequency and azimuthal structure; optimality is based only on the acoustic propagator, being agnostic with respect to the turbulent instability dynamics---the only included information about the source is its spatial location. The HEAR operator is built with a physically-informed source-masking matrix, and a source term constrained to having quadrupolar nature. These features render the HEAR operator low-rank, exhibiting gain separations similar to those identified in experimental data. Along with the azimuthal source content of elliptical jets, the low-rank nature of HEAR helps explain why elliptical jets sound like their circular counterparts. When the hydrodynamic structures in an elliptical jet are projected onto an azimuthal Fourier basis, significant energy is found across a few azimuthal modes. However, HEAR demonstrates that for downstream observers, acoustic efficiency decays strongly with increasing azimuthal mode number. Taken together, this explains why elliptical jets can exhibit an axisymmetric acoustic field at low polar angles. This work demonstrates that the acoustic efficiency of the propagator plays a much stronger role than the shape of the hydrodynamic field in determining the overall acoustic character of these jets at low polar angles and subsonic Mach numbers.
\end{abstract}


\section{Introduction}
Noise reduction in commercial aviation is a strong motivator of studies considering the sound emitted by jets issuing from circular nozzles. Many efforts in jet-noise reduction use Lighthill's eighth-power law \citep{lighthill1952sound} as a focal point, motivating an increase in engine size and bypass-ratio for commercial jets \citep{liu2022development}. However, the larger engine brings the exhaust flow closer to structures of the aircraft, such as the wing, creating additional noise through jet-surface interactions \citep{ffowcswilliams.hall1970aerodynamic}. One possible method of mitigating this noise is to increase the distance between the nozzle lip and the wing \citep{cavalieri2014scattering} by using a non-axisymmetric nozzle geometry. While only a small departure from a circular geometry, the elliptical jet can produce flow and sound fields that differ from its circular counterpart, owing to its azimuthal inhomogeneity \citep{callaghan.coles1957far,ho.gutmark1987vortex}. Though the elliptical geometry seems promising, the mechanisms that dictate the sound directivity of an elliptical free-jet are not well understood, and have not been directly characterised in literature.

The azimuthal directivity of an elliptical free-jet depends on its jet-exit boundary-layer state. When a subsonic elliptical jet is initially turbulent, it appears acoustically indistinguishable from its axisymmetric counterpart in overall sound-pressure level (OASPL). A broad range of measurements for subsonic, turbulent elliptical jets between aspect-ratios $\mathrm{AR}\in[1,4]$ have shown remarkable similarity in both their far-field azimuthal directivity patterns and OASPL at otherwise equivalent conditions \citep{callaghan.coles1957far,powell1958experimental,amaral2023measurements,beekman2024acoustic}. For an initially laminar subsonic jet, on the other hand, clear azimuthal asymmetry has been observed by \citet{bridges.hussain1987roles}, along with substantially higher OASPL along both the major and minor axes, compared to the circular jet. The laminar measurements in that study were performed for a maximum jet-Mach number of $M_j=0.35$, at which point the boundary layer transitioned to turbulence and the sound fields tended towards that of the equivalent circular case. It is important to clarify that most of these observations were on the basis of OASPL, which can mask variations in sound pressure level (SPL) at specific frequencies. If acoustic spectra are analysed in terms of a power spectral density, more nuanced differences between circular and elliptical jets may emerge at individual frequencies.

\begin{figure}
\centering
\includegraphics[]{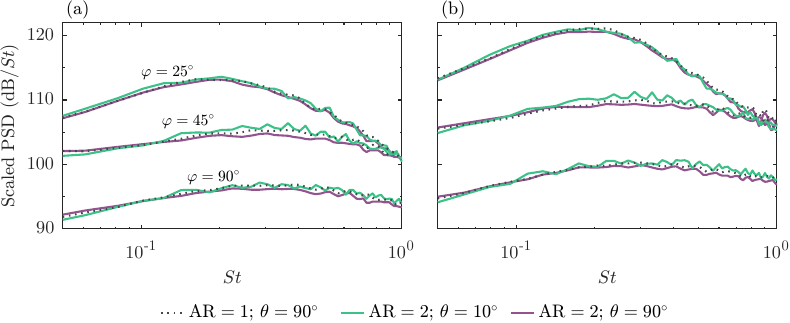}
\caption{Comparison between the narrowband far-field acoustic spectra for the circular and $\mathrm{AR}=2$ elliptical jets at $M_a=0.7$ (a) and $M_a=0.9$ (b), using data adapted from \citet{amaral2023measurements}. Each subplot shows the spectra for polar angles $\varphi=[25,45,90]\degree$.}
\label{fig:acoustics}
\end{figure}

On a per-frequency basis, the subsonic elliptical jet may exhibit asymmetry in azimuth \citep{proenca.lawrence2022farfield,amaral2023measurements,beekman2024acoustic}, but these differences are slight, and can be easily overlooked. Indeed, they have not been closely examined in the literature. The azimuthal asymmetry in elliptical free-jet noise was briefly noted by \citet{proenca.lawrence2022farfield} to interpret their installed-noise observations, but the underlying physical mechanisms were not considered. An example set of acoustic spectra is shown in \cref{fig:acoustics}, using data from \citet{amaral2023measurements}. The asymmetry, though slight, is present at all observer positions, but is most notable between polar angles of $40\degree$ to $50\degree$. The level of asymmetry is seen to increase with Mach number and nozzle eccentricity. While the asymmetry observed in the subsonic regime is relatively mild, and confined to certain observer angles, supersonic elliptical jets exhibit strong azimuthal asymmetry at all observer locations, in both OASPL and per-frequency bases \citep{kinzie.mclaughlin1999aeroacoustic,edgington-mitchell2015multimodal,beekman2024acoustic}. As yet, it is not clear why the same level of asymmetry is not observed in the subsonic regime.%

Lighthill's acoustic analogy \citep{lighthill1952sound} provides a useful tool to explore why subsonic circular and elliptical jets tend to exhibit similar azimuthal directivities. In this formulation, the equations of fluid motion are reposed as an inhomogeneous wave equation to draw a link between the acoustic field and the turbulent fluctuations in the jet. The source of sound in Lighthill's acoustic analogy is described by the double divergence of a product of turbulent-flow quantities. While the analogy should provide exact results, its evaluation requires costly computations \citep[see][]{mollo-christensen1967jet} and the knowledge of the complete turbulent field. Within this stochastic turbulent source field, \citet{crow.champagne1971orderly} demonstrated the existence of coherent structures, which are characterised by a convected, wavelike formation that grows and decays along the streamwise direction, in the shape of a wavepacket \citep{jordan.colonius2013wave}. Recently, it has been shown that sources containing these wavepackets are able to capture some of the key features of jet noise \citep{suzuki.colonius2006instability,cavalieri2012axisymmetric,jordan.colonius2013wave}. This discovery enabled many source-modelling approaches, serving as a lens through which jet-noise production can be analysed \citep{cavalieri2019wavepacket}.

However, analysis of the source-field structure alone can be misleading, particularly in the case of subsonic jets: as Lighthill pointed out, only 0.01\% of the source fluctuation energy is efficient in driving sound waves \citep{lighthill1952sound}. The analysis of \citet{crighton1975basic} showed that this small, acoustically efficient, piece of the jet could be found by considering the filtering operation provided by the wave equation and associated Green's function. Following this, a similar analytical study tailored to circular-jet noise was conducted by \citet{michalke1970wave} and \citet{michalke.fuchs1975turbulence}. Without explicit consideration of the source field, aside from its azimuthal periodicity, these authors characterised the strong relationship between azimuthal structure (described by azimuthal Fourier modes) and acoustic efficiency. Low-order azimuthal modes $m=[0,1,2]$ were identified as the most acoustically efficient for far-field noise at low polar angles. This was confirmed experimentally for axisymmetric jets with Mach numbers up to 0.6 \citep{cavalieri2012axisymmetric}, and then up to 0.9 \citep{hasparyk2024identification}. In sum, these studies show that even without knowledge about the sound-source field, the action of the acoustic propagator can be used to characterise features of the underlying sound-generation mechanisms in jet noise. 

Though the hydrodynamic structure of circular and elliptical jets differ, particularly in azimuth, the acoustic fields they produce are, as discussed above, remarkably similar. Given the azimuthal selectivity of the acoustic propagator \citep{michalke1970wave}, we ask to what degree this similarity may be explained by the propagation operator. While the azimuthal-filtering property of the propagator can be explored analytically, as done by Michalke, it is not so analytically straightforward to do so for the inhomogeneous streamwise and radial directions without first defining an analytical source function. We therefore propose to explore the Lighthill propagation operator, focusing on its filtering property, and extending numerically the approach followed by Michalke. We do so by considering the propagation operator in the framework of resolvent analysis---the resolvent operator in the framework of Lighthill's acoustic analogy amounts to a discretised, matrix representation of the aeroacoustic integral solution to the inhomogeneous Helmholtz equation. Following a general exploration of the properties of the propagator, the tool is then used to provide an explanation for the surprisingly symmetric azimuthal directivity heard in subsonic elliptical jets. 

Resolvent analysis \citep{trefethen1993hydrodynamic} is used to compute optimal amplification mechanisms for a given linear operator that is subject to external forcing. Solution of the optimisation problem takes the form of singular-value decomposition (SVD) which yields optimal, orthogonal bases that span the forcing and response spaces. The corresponding modes are ordered by their amplification importance, as quantified by the singular values, each of which represents the gain associated with a given forcing--response mode pair \citep{jovanovic2021bypass}. While originally used for receptivity analysis in laminar flows \citep{jovanovic2004modeling}, resolvent analysis, when formulated via linearisation about the time-averaged turbulent flow, can provide a framework for exploring the emergence of coherent structures \citep{mckeon.sharma2010criticallayer}. Resolvent analysis has been extensively used to study turbulent jets, proving an appropriate framework for modelling coherent structures in jets \citep{jeun2016inputoutput,schmidt2018spectral,lesshafft2019resolventbased,nogueira2019largescale,cavalieri2019wavepacket} and for exploring sound generation mechanisms \citep{pickering2021resolventbased,bugeat2024acoustic, hasparyk2024identification}.

While in the above studies the resolvent analysis is cast in terms of a linear operator associated with a time-averaged shear flow, it has also been used in the framework of Lighthill's acoustic analogy where it can provide insight regarding the optimal source fields \citep{cavalieri2019wavepacket,abreu2019resolvent}. Motivated by \citet{abreu2019resolvent}, the present work explores the efficiency of the individual azimuthal modes of a free jet through a similar resolvent analysis formulation (termed Helmholtz-Equation Acoustic Resolvent (HEAR)) and assesses how the azimuthal organisation of subsonic elliptical jets affects their acoustic efficiency.

The primary objective of this study is to explain the counterintuitive azimuthal directivity of elliptical-jet noise. To this end, we develop HEAR; a novel resolvent-based model centred around the free-space Green's function operator, which enables a direct link between the optimal azimuthal structure of an acoustic source and its far-field sound radiation, through the resolvent gains. These gains give a direct metric of acoustic efficiency and along with the associated forcing and response modes, are thereby used as a vehicle to examine the acoustic propagator for elliptical-jet noise and explain its unexpected azimuthal behaviour. This explanation requires a consideration of the three fundamental elements of jet noise: the source, the propagator, and the far-field sound. To this end, the paper is organised as follows: in \cref{sec:HEAR} we present the HEAR formulation while also disambiguating the method from acoustic resolvent analyses. We then begin our three-part story with a discussion of the source: \Cref{sec:source_structure} highlights the complexity of the elliptical-jet source through elliptical wavepackets modelled using one-way Navier--Stokes (OWNS) equations, and their subsequent comparison to the optimal source structures revealed by HEAR. We then turn to the propagator in \cref{sec:res_gains_low_rank}, where the gains from the HEAR operator are analysed and used to explain the low-rank azimuthal behaviour of jet noise. The filtering of the source by the propagator leads us to the final component, the far-field directivity characteristics. These characteristics are  examined in \cref{sec:acoustic_axisymmetry} in the context of elliptical-jet noise, through the HEAR response modes and a sound field created by propagating the OWNS-based source modes. Taken together, the story of the source, the propagator, and the resultant far-field sound provide a clear explanation as to why a subsonic elliptical jet may produce azimuthally axisymmetric sound. Finally, the main conclusions of the analyses are summarised in \cref{sec:conclusions}.

\section{The HEAR framework for jet-noise propagation}\label{sec:HEAR}
The far-field signature of sound generated aerodynamically is determined by two factors: the hydrodynamic source and the acoustic propagator. We postulate that the properties of the propagation operator are the primary factor in explaining the azimuthal directivity characteristics of turbulent jets, irrespective of their geometry. To analyse the propagation operator, we present the HEAR (Helmholtz-Equation Acoustic Resolvent) framework, which is a general approach for interrogating the acoustic propagator associated with the Helmholtz equation. A form of this methodology was outlined in \citet{cavalieri2019wavepacket}, and also used by \citet{abreu2019resolvent}---who employed a tailored Green's function in the context of an acoustic scattering problem. We introduce the term \bsq{HEAR} for this class of Helmholtz-based resolvent formulations and to distinguish it from what has been termed \bsq{acoustic resolvent}, in which the resolvent operator is instead constructed from the linearised Navier--Stokes (LNS) equations. In this section we first revisit the results of \citet{michalke.fuchs1975turbulence}, which provide an analytical solution for the azimuthal integral of the acoustic propagator. This serves as a precursor and validation benchmark for the HEAR formulation; HEAR captures the same azimuthal selectivity, without the assumptions required for an analytical solution. We then specify the particular form of HEAR appropriate for modelling jet noise, to interrogate the azimuthal characteristics of jet directivity. 

\subsection{Azimuthal selectivity of the free-space Green's function}\label{sec:azimuthal_selectivity}
Through an analytical simplification of the propagation operator, \citet{michalke.fuchs1975turbulence}, building upon their earlier work \citep{michalke1970wave}, showed that far-field sound relates to the azimuthal structure of the source: acoustic efficiency decreases exponentially with increasing azimuthal wavenumber at low polar angles. For higher polar angles, the relative acoustic efficiency of azimuthal source modes changes, with the low-order helical modes having comparatively greater importance. These works highlight the importance of the acoustic propagator in turbulent-jet noise, suggesting that the relative strength of various azimuthal modes in the hydrodynamic field may be of little consequence in determining the far-field sound, given the orders-of-magnitude difference in propagation efficiency. The strength of the filtering by the propagator suggests that only hydrodynamic structures with low azimuthal wavenumber ($m\leq3$) will significantly contribute to far-field sound---this is precisely what is observed in experiments \citep{cavalieri2012axisymmetric,hasparyk2024shape}. The analytical result of \citet{michalke.fuchs1975turbulence} and the present HEAR formulation share the same starting point: the azimuthally-decomposed integral solution of Lighthill's acoustic analogy. HEAR extends this perspective by retaining the axial and radial source integrations numerically and by quantifying the resulting source-to-observer mapping through the resolvent gains. %

In the framework of Lighthill's acoustic analogy, sound radiated by an equivalent source located at $\boldsymbol{y}$, to an observer at $\boldsymbol{x}$, is described by an inhomogeneous Helmholtz equation
\begin{equation}\label{eq:helmholtz}
    \nabla^2 \skew2\hat{p}_{\omega}\left(\boldsymbol{x},
    \omega\right) + k^2\skew2\hat{p}_{\omega}\left(\boldsymbol{x},
    \omega\right) = -\hat{s}_{\omega}\left(\boldsymbol{y},
    \omega\right),
\end{equation}
where $p$ is the acoustic pressure, $s$ denotes the source, $\omega$ denotes angular frequency, and $\hat{(\cdot)}_{\omega}$ indicates a variable after a Fourier transform in time. The final parameter in \cref{eq:helmholtz} is the non-dimensional acoustic wavenumber, $k$. It is important to note that $k$ relates to an arbitrary source, but is defined in this work in terms of jet-based parameters---the source term remains arbitrary---to enable direct comparison of results to the jet-noise observations in literature. Under the present normalisation, $k=2\upi StM_a$, where $St=fD/U_j$ is the Strouhal number, $f$ is the temporal frequency, $D$ is the diameter of the jet nozzle, and $U_{j}$ is the jet-exit velocity. The acoustic Mach number is defined as $M_a=U_{j}/c_{\infty}$, where $c_{\infty}$ is the ambient speed of sound. For the results herein, unless otherwise stated, $k$ is calculated for a given $St$ using $M_a=0.9$. This choice is made to ensure that the analyses are performed for the range of acoustic wavenumbers that may be relevant for the kind of high-subsonic-jet noise sources discussed most frequently in the literature. 

\begin{figure}
\centering
\includegraphics[]{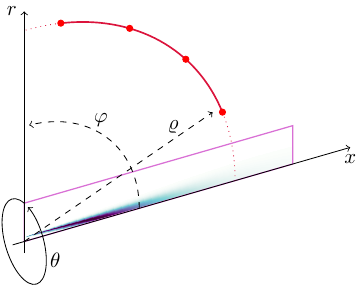}
\caption{A diagram of the HEAR system. The purple rectangle indicates the source-mesh region and shows the source mask, $\mathsfbi{B}$. The observer points are placed along the illustrative polar arc in red.}
\label{fig:diagram}
\end{figure}

The solution to \cref{eq:helmholtz} is obtained as 
\begin{equation}\label{eq:GreensSoln}
    \skew2\hat{p}_{\omega}\left(\boldsymbol{x},\omega\right) = \int_{\boldsymbol{y}} \hat{s}_{\omega}\left(\boldsymbol{y},\omega\right)G\left(\boldsymbol{x},\boldsymbol{y},\omega\right)\diff\boldsymbol{y},
\end{equation}
where $G$ is the free-space Green's function given by,
\begin{equation}\label{eq:G}
    G\left(\boldsymbol{x},\boldsymbol{y},\omega\right) = \frac{\ee ^{\ii k|\boldsymbol{x} - \boldsymbol{y}|}}{4\upi |\boldsymbol{x} - \boldsymbol{y}|},
\end{equation}
and $|\boldsymbol{x} - \boldsymbol{y}|$ is the Euclidean distance between the observer ($\boldsymbol{x}$) and the source ($\boldsymbol{y}$). In this work, the source is described in cylindrical coordinates $(x_s,r_s,\theta_s)$, where $x$ is aligned with the jet axis, $r$ is the cylindrical radius, and $\theta$ is the azimuthal angle; this source structure will be used even when discussing elliptical jets, after the elliptical modes are represented using a cylindrical basis. As jet noise has a strong polar-directivity component, in addition to the possibility of azimuthal directivity, an observer arc is defined in spherical coordinates $(\varrho_o,\varphi_o,\theta_o)$, where $\varrho$ is the spherical radius, and $\varphi$ is the polar angle measured from the downstream-jet axis. The subscripts $(\cdot)_s$ and $(\cdot)_o$ represent the source and observer, respectively. All lengths in this work are non-dimensionalised by $D$. The diagram in \cref{fig:diagram} details the coordinates for the source and observer used throughout this study. The Euclidean distances using the cylindrical source and spherical observer coordinates are therefore
\begin{equation}\label{eq:R}
    |\boldsymbol{x} - \boldsymbol{y}| = \sqrt{\varrho_o^2 + r_s^2- x_s^2-2\varrho_o\left[x_s\cos(\varphi_o) + r_s\sin(\varphi_o)\cos(\theta_o-\theta_s)\right]}.
\end{equation}

To analyse the azimuthal dependence of the sound field, we first perform an azimuthal Fourier expansion of the source term,
\begin{equation}\label{eq:ft_source}
    \hat{s}_{\omega}\left(\boldsymbol{y},\omega\right) = \sum_{m=-\infty}^{\infty}\hat{s}_{m,\omega}\left(x_s,r_s,m,\omega\right)\ee ^{\ii m\theta_s},
\end{equation}
where $m$ is the azimuthal wavenumber, and variables Fourier-transformed in azimuth are denoted with $\hat{(\cdot)}_{m}$. By definition, the modes described by $+m$ and $-m$ are conjugate pairs. Using \cref{eq:G} and \cref{eq:ft_source}, the acoustic pressure described in \cref{eq:GreensSoln} can be rewritten as
\begin{equation}\label{eq:GreensSolnSubbed}
    \skew2\hat{p}_{\omega}\left(\boldsymbol{x},\omega\right) = \frac{1}{4\upi}
    \iiint\sum_{m=-\infty}^{\infty}\hat{s}_{\omega,m}\left(x_s,r_s,m,\omega\right)\frac{\ee ^{\ii \left(m\theta_s+k|\boldsymbol{x} - \boldsymbol{y}|\right)}}{|\boldsymbol{x} - \boldsymbol{y}|}\,r_s\diff r_s \diff\theta_s\diff x_s.
\end{equation}
As outlined in \citet{cavalieri2012axisymmetric}, there is a direct correspondence between azimuthal wavenumbers in the source and the azimuthal structure of the observed acoustic radiation. Hence, for a given source-azimuthal mode $m$, 
\begin{equation}\label{eq:GreensSolnSubbed_m}
    \skew2\hat{p}_{m,\omega}\left(x_o,r_o,m,\omega\right) = \frac{1}{4\upi}
    \iiint\sum_{m=-\infty}^{\infty}\hat{s}_{m,\omega}\left(x_s,r_s,m,\omega\right)\frac{\ee ^{\ii \left(m\theta_s+k|\boldsymbol{x} - \boldsymbol{y}|\right)}}{|\boldsymbol{x} - \boldsymbol{y}|}\,r_s\diff r_s \diff\theta_s\diff x_s.
\end{equation}

From \cref{eq:GreensSolnSubbed_m}, a gain-like metric of the system associated with a given azimuthal mode of the source can be described by the azimuthal integral
\begin{equation}\label{eq:GreensIntegral}
    I_{\theta_s}\left(x_o,r_o,x_s,r_s,m,k\right)=\int_{\theta_s} \frac{\ee ^{\ii \left(m\theta_s+k|\boldsymbol{x} - \boldsymbol{y}|\right)}}{|\boldsymbol{x} - \boldsymbol{y}|}\,\diff\theta_s.
\end{equation}
This integral encodes the effect of azimuthal variations within the source, which determines the acoustic efficiency of a given azimuthal source mode. An analytical solution for $I_{\theta_s}$ is provided by \citet{michalke1970wave} as
\begin{equation}\label{eq:bessel}
    I_{\theta_M}\left(\varrho_o,\varphi_o,r_s,m,k\right)=\frac{2\upi\ii ^{m}}{\varrho_o}\mathrm{J}_m\left(kr_s\sin\varphi_o \right),
\end{equation} 
where $\mathrm{J}_m$ is the Bessel function of the first kind, of order $m$. However, this solution is only valid under the far-field assumption ($\varrho_o\gg x_s,\; r_s$), while \cref{eq:GreensIntegral} is exact for all source and observer points where $\boldsymbol{x} \neq \boldsymbol{y}$. 

\begin{figure}
    \centering
        \includegraphics[]{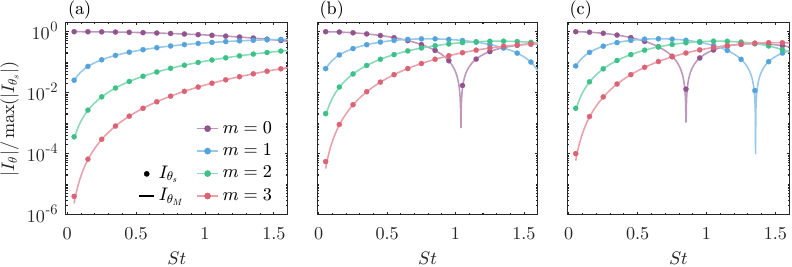}
    \caption{Numerical integral approximation of $|I_{\theta_s}|$ plotted against $|I_{\theta_M}|$ \citep{michalke1970wave}, as a function of $St$. The data are normalised by the maximum of $|I_{\theta_s}|$ for $m=0$, and are shown for $\varrho_o=100$ at $\varphi_o=20\degree$ (a), $\varphi_o=55\degree$ (b), and $\varphi_o=90\degree$ (c).}
    \label{fig:greens_bessel}
\end{figure}

\Cref{fig:greens_bessel} shows a comparison between $I_{\theta_s}$, integrated numerically, and $I_{\theta_M}$ for a far-field observer. Immediately evident is the equivalence between the two quantities at all $St$ and $\varphi_o$ considered, which validates the current numerical approach. Furthermore, the results show that at low polar angles, an $m=0$ mode should contribute to most of the sound. In these low polar angle cases, $|I_{\theta_s}|$ is at least an order of magnitude larger for $m=0$ than it is for $m=1$, the next-most-efficient mode. At higher polar angles, the separation between all azimuthal modes becomes less pronounced, indicating the relevance of higher-order modes for sideline noise radiation. The integral \cref{eq:GreensIntegral}, which is simply a general form of Michalke's Bessel function solution, highlights the strong azimuthal filtering of the source by the Green's function and the azimuthal selectivity of the radiated sound. %

The analytical results of \citet{michalke.fuchs1975turbulence}, coupled with experimental observations \citep{cavalieri2012axisymmetric}, illustrate the importance of azimuthal interference within the sound--source field. Consistent with the terminology of \citet{michalke.fuchs1975turbulence}, this interference is a result of the phase variation within the source and is mathematically encoded in the action of the Green's function under the integral solution of the acoustic analogy. While analogous acoustic-efficiency arguments may be revealed when including the streamwise and radial integrals, and thus all source interferences, analytical solutions are not readily available in the general case. In what follows, we therefore consider the complete volume integral, cast in the resolvent framework, to numerically assess the streamwise and radial extensions of the analysis and discussion provided above. By incorporating integration weights for the axial and radial directions, the full Helmholtz-integral operator provides a more complete picture of acoustic propagation than the simplified form of \citet{michalke.fuchs1975turbulence}. The aforementioned integral operation, \(p=\textstyle{\int_{\boldsymbol{y}}} Gs\diff\boldsymbol{y}\), can be recast as a matrix operation with the form \(\boldsymbol{p}=\mathsfbi{R}\boldsymbol{s}\) \citep{cavalieri2019wavepacket}. In this form, it is evident that the action of the resolvent operator and the Green's-function integrals are one and the same: \(\mathsfbi{R}\equiv \textstyle{\int_{\boldsymbol{y}}} G \diff\boldsymbol{y}\). This formulation can then be used to identify the optimal sources that are permitted, and most amplified, by the aeroacoustic integral. %

\subsection{The HEAR formulation}\label{sec:HEARformulation}

For a given aeroacoustic source with acoustic wavenumber ($k$) and azimuthal Fourier mode ($m$), \cref{eq:GreensSolnSubbed_m} describes the corresponding acoustic-pressure response at the observer. To extend the analysis of \citet{michalke.fuchs1975turbulence}, and consider the azimuthal selectivity of the acoustic propagator with minimal assumptions, the approach of \citet{abreu2019resolvent} is followed: we seek to identify the source-azimuthal structures that most effectively radiate as sound through a resolvent-analysis framework. To this end, the integral solution in \cref{eq:GreensSolnSubbed_m} is rewritten in a discretised operator form (dropping the hats denoting Fourier-transformed variables, and keeping them implicit to the formulation) as
\begin{equation}\label{eq:res2}
    \boldsymbol{p} = \mathsfbi{R}\boldsymbol{s}=\mathsfbi{G}\mathsfbi{W}_{\boldsymbol{y}}\boldsymbol{s}.
\end{equation}
Here $\mathsfbi{R}=\mathsfbi{G}\mathsfbi{W}_{\boldsymbol{y}}$ is the resolvent operator, which maps the source fluctuations (input) to the radiated sound (output), $\mathsfbi{G}$ is the discretised Green's function matrix, evaluated at all source and observer location pairs, and $\mathsfbi{W}_{\boldsymbol{y}}$ is a diagonal matrix containing the quadrature weights for integration over the relevant source domain $\boldsymbol{y}$. 

While the input--output relationship in \cref{eq:res2} is an exact expression of the aeroacoustic integral, it lacks the specificity needed to isolate regions of the source and observer fields that are physically relevant to a system of interest. Hence, it is desirable to tailor the fields with a mask, imposed similarly to previous acoustic-resolvent works \citep{pickering2021resolventbased,karban2023empirical,bugeat2024acoustic}. The source and observer fields are masked through the diagonal matrices $\mathsfbi{B}$ and $\mathsfbi{C}$, respectively, and are defined by
\begin{equation}\label{eq:pircle}
    \skew2\mathring{\boldsymbol{p}} = \mathsfbi{C}\boldsymbol{p}
\end{equation}
and
\begin{equation}\label{eq:sircle}
    \mathsfbi{B}\skew1\mathring{\boldsymbol{s}} = \boldsymbol{s}.
\end{equation}
Substituting \cref{eq:pircle} and \cref{eq:sircle} into \cref{eq:res2} gives the tailored form of the discretised aeroacoustic integral as
\begin{equation}\label{eq:res_masked}
    \skew2\mathring{\boldsymbol{p}} = \mathsfbi{C}\mathsfbi{R}\mathsfbi{B}\skew1\mathring{\boldsymbol{s}}.
\end{equation}
The exact selection of the masks used for jet noise analysis will be discussed in detail in \cref{sec:mask}. In this work, the tailored form of the aeroacoustic integral allows for a more focused analysis of acoustic propagation relevant for jet noise, through the propagation operator $\mathsfbi{CRB}$. 

The character of the propagation operator may be interrogated by seeking the source and response pairs that are optimal in terms of their gains \citep{mckeon.sharma2010criticallayer}, which are defined through a generalised Rayleigh quotient
\begin{equation}\label{eq:rayleigh}
    \sigma^2 = \frac{\langle \skew2\mathring{\boldsymbol{p}},\skew2\mathring{\boldsymbol{p}} \rangle_p}{\langle \skew1\mathring{\boldsymbol{s}},\skew1\mathring{\boldsymbol{s}}\rangle_s},
\end{equation}
where $\langle\cdot,\cdot\rangle_W$ denotes an inner product associated with a norm, $W$. These inner products can be approximated numerically by
\begin{equation}
    \langle \skew2\mathring{\boldsymbol{p}}, \skew2\mathring{\boldsymbol{p}} \rangle_p=\skew2\mathring{\boldsymbol{p}} ^{\dagger} \mathsfbi{W}_p  \skew2\mathring{\boldsymbol{p}} 
\end{equation}
and
\begin{equation}
    \langle \skew1\mathring{\boldsymbol{s}}, \skew1\mathring{\boldsymbol{s}} \rangle_s=\skew1\mathring{\boldsymbol{s}}^{\dagger} \mathsfbi{W}_s  \skew1\mathring{\boldsymbol{s}},
\end{equation}
where the superscript $\dagger$ denotes the Hermitian transpose, and $\mathsfbi{W}_s$ and $\mathsfbi{W}_p$ are the diagonal weighting matrices associated with the inner products for the source and response, respectively. In the present work, $\mathsfbi{W}_s$ and $\mathsfbi{W}_p$ are the quadrature weights for integration over the respective source and observer domains, in their respective coordinate systems.

The propagation operator is interrogated through singular-value decomposition of a weighted resolvent operator \citep{towne2018spectral}
\begin{equation}\label{res3}
\skew{3}\tilde{\mathsfbi{R}}=\mathsfbi{W}_p^{1/2}\mathsfbi{C}\mathsfbi{R}\mathsfbi{B}\mathsfbi{W}_s^{-1/2} = \skew{4}\tilde{\mathsfbi{U}}\mathsfbi{\Sigma}\skew{4}\tilde{\mathsfbi{V}}^{\dagger},
\end{equation}
and the gains described in \cref{eq:rayleigh} are readily found as the ordered singular values within the diagonal matrix $\mathsfbi{\Sigma}=\mathrm{diag} (\sigma_1,\sigma_2,\ldots)$. The weighted resolvent operator---also referred to as the HEAR operator in subsequent sections---is used over the original propagation operator ($\mathsfbi{CRB}$) in the SVD to ensure optimality in the norms. The respective orthonormal forcing (source fluctuations) and response (radiated sound) modes, which are linked through the gains, are found in the columns of the matrices
\begin{equation}
\begin{gathered}
\mathsfbi{V} = \mathsfbi{W}_s^{-1/2}\skew{4}\tilde{\mathsfbi{V}}=[\boldsymbol{v}_1,\boldsymbol{v}_2,\ldots],\\
\mathsfbi{U} = \mathsfbi{W}_p^{-1/2}\skew{4}\tilde{\mathsfbi{U}}=[\boldsymbol{u}_1,\boldsymbol{u}_2,\ldots].
\end{gathered}
\end{equation}

\subsubsection{Generality and interpretation of HEAR}\label{sec:generality}
The HEAR operator $\skew{3}\tilde{\mathsfbi{R}}$ is constructed separately for each acoustic wavenumber ($k$) and azimuthal wavenumber ($m$). This analysis in terms of an azimuthal Fourier decomposition can be performed for geometries which are axisymmetric or non-axisymmetric. In fact, \citet{chakrabarti2021representing} demonstrates that the near-field acoustic intensity of even an $\mathrm{AR}=8$ rectangular jet can be accurately reproduced with azimuthal Fourier modes $|m|\leq{3}$. Furthermore, the rotational invariance of the free-space Helmholtz Green's function ensures that the propagation operator is unaffected by the source geometry. Thus, the HEAR formulation presented in this paper is valid for any source geometry, including elliptical jets. The only difference for a non-axisymmetric source is one of interpretation: the physical instability structures no longer coincide with individual azimuthal Fourier modes, but project onto several of them. The Fourier modes for any non-axisymmetric field remain an orthogonal basis, and the rotationally invariant propagator amplifies each mode independently. HEAR therefore still yields the optimal amplification for every azimuthal mode, and fully describes the optimality of systems of arbitrary azimuthal symmetry.

After SVD of the HEAR operator, the resultant forcing modes and gains describe optimal source amplification, without any consideration of the turbulence or hydrodynamics. At its core, the HEAR formulation does not contain any information about the fluid flow. The response modes represent acoustic fields, and the forcing modes represent the sources of sound, regardless of the physical origin of those sources. This is distinct from the acoustic-resolvent formulation, which builds the resolvent operator from the linearised Navier--Stokes equations, and constrains the response modes to the acoustic field. In acoustic resolvent, the forcing modes thus represent non-linear flow structures and effects feeding instability waves, which are then amplified by the LNS operator. The operator itself, and what the forcing modes represent, are fundamentally different in acoustic resolvent and HEAR. This comparison is summarised in \cref{tab:hear_acoustic_res_comp}.

\begin{table}
  \begin{center}
  \begin{tabular}{l @{\hskip 1.75em} c @{\hskip 1.75em} c}
    Attribute               & HEAR                  & Acoustic resolvent\\[4pt]
    Governing operator      & \cref{eq:G}           & LNS\\
    Input modes             & acoustic source       & non-linear forcing\\
    Output modes            & acoustic pressure     & acoustic pressure\\
    Input/output domains    & independent           & equivalent \\
  \end{tabular}
  \caption{Comparison between the main attributes of the HEAR and acoustic-resolvent formulations.}
  \label{tab:hear_acoustic_res_comp}
  \end{center}
\end{table}

The strength of HEAR analysis is in the identification of the optimal amplification mechanisms, which are solely determined by the physical filtering effect of the propagation operator. For the propagator alone to govern the sound field, it should exhibit low-rank behaviour, where the leading singular value is significantly larger than the suboptimal singular values. However, the neutral stability of wave propagation suggests that the general HEAR operator is not necessarily low-rank. This is where the flexibility in choosing the form of the HEAR operator specific to a particular problem---as enabled through \cref{eq:res_masked}---is important. For example, in the work of \citet{abreu2019resolvent}, the scattering mechanisms captured by the tailored Green's function constitute an important selection mechanism, and this is borne out in the leading resolvent modes. In our case, the aeroacoustic source is driven by a turbulent jet. By incorporating jet-like characteristics into the formulation, HEAR is able to capture the low-rank behaviour of jet noise. Augmenting the filtering of the Green's function, the HEAR formulation achieves this through two key characteristics: the use of a source mask, and the restriction of the source term to be quadrupolar (\cref{sec:mask,sec:quadrupolar_source}). A mask and quadrupolar source condition are a minimal set of constraints sufficient to render the operator representative of a jet---together they give the \bsq{propagator} for jet noise, which is referred to throughout this paper. To the best of the authors' knowledge, this particular form of resolvent analysis has not been considered previously. %

\subsection{Shaping the jet-noise source}\label{sec:mask}
In the HEAR formulation, the source and observer grids are defined independently and in separate spatial regions, as is typically done for aeroacoustic propagation; sources are defined in the hydrodynamic field and responses in the acoustic far-field. To ensure that the structures obtained in the formulation are representative of jet dynamics, the masks $\mathsfbi{B}$ and $\mathsfbi{C}$ are used in HEAR to specifically tailor the spatial characteristics of the system analysed. The use of masks in this way is similar to previous acoustic-resolvent studies, where relevant portions of the input and output fields are specified using mask matrices \citep{garnaud2013global,jeun2016inputoutput,pickering2021resolventbased,karban2023empirical,bugeat2024acoustic}.

\begin{figure}
\centering
\includegraphics[]{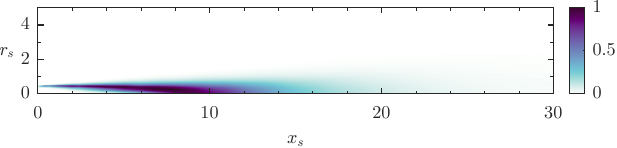}
\caption{Contour of the source mask, $\mathsfbi{B}$, used in the present HEAR analysis.}
\label{fig:source_mask}
\end{figure}

HEAR is here applied to the aeroacoustic integral, with masks chosen to locate source structures within the jet and at selected observer locations. The observer mask $\mathsfbi{C}$ is an identity matrix, providing equal weighting to all locations on the observer grid. The shape of the source is not implicit in the HEAR formulation, and thus the source mask $\mathsfbi{B}$ is used to localise the source in a region where an equivalent jet-source field is assumed. The choice of a mask is informed by the physical source for the particular problem being analysed. For this jet-noise study, we have modelled it on the momentum term in the $xx$-component of the linearised Lighthill stress tensor \citep{lighthill1952sound}. The mask used herein, shown in \cref{fig:source_mask}, is $B = \ogmask{}$, where $\bar{u}$ is the time average of the streamwise velocity field of an $M_a=0.9$ axisymmetric jet computed from a large-eddy simulation (LES) \citep{bres2018importance,towne2023database}, and $u_{\mathrm{RMS}}$ is the root-mean-square of the same velocity component. The mask is normalised by its maximum value, and is not frequency specific. This particular mask constrains the source to regions of non-zero mean and non-zero turbulent velocity fluctuation. Such a mask is appropriate since the sound is indeed driven by the velocity fluctuations. Indeed, provided $\mathsfbi{B}$ aligns with the source region expected to generate jet noise, Appendix \ref{app:masks} finds that the qualitative characteristics of the HEAR predictions are insensitive to specific form of $\mathsfbi{B}$. It is emphasised that the source mask does not impose a particular source structure within the jet; the choice of a jet-like mask simply facilitates resolvent modes which could physically exist in a turbulent jet.

This use of a mask to tailor the resolvent analysis for an exploration of sound sources in jets, along with the inclusion of streamwise and radial structure, allow us to go beyond what was done by \citet{michalke.fuchs1975turbulence}---where the assumptions were made regarding the observer position, and wavelike character of the axial, radial, and azimuthal structure of the source. The HEAR formulation is not only more general, but explicitly computes optimal propagative behaviour, where amplification mechanisms are quantified by the resolvent gains.

\subsection{Quadrupolar source-term specification}\label{sec:quadrupolar_source}
HEAR is formulated around an inhomogeneous wave equation to provide a model that is capable of characterising any acoustic propagator. However, the most efficient radiators of sound may not necessarily (and in fact will not) correspond to sources that can exist within a given flow. Lighthill's acoustic analogy provides the connection between the jet hydrodynamics and acoustic far field \citep{lighthill1952sound}. In Lighthill's derivation, the source term in the wave equation is the double divergence of a stress tensor, which demonstrates that the jet-noise sound source must be a quadrupole. To ensure that the HEAR formulation is consistent with Lighthill's acoustic analogy, the source term in the integral given in \cref{eq:GreensSoln} must also be the double divergence of a tensor $\mathsfbi{S}$,
\begin{equation}\label{eq:sourceToTensor}
    \boldsymbol{s}(\boldsymbol{y},\omega) = \nabla\boldsymbol{\cdot}\left(\nabla\boldsymbol{\cdot} \mathsfbi{S}\left(\boldsymbol{y},\omega\right)\right).
\end{equation}
Mathematically, this is equivalent to zeroing the monopolar and dipolar source moments. Physically, this states that there can be no external injection of mass or momentum into the system. A single component of the source tensor is $S_{ij}$, where $i$ and $j$ correspond to directions in the three coordinate axes of the source ($ij=xx,xr,rr,...$ in cylindrical coordinates). Azimuthal Fourier-expansion of any source-tensor component $S_{ij}$ can be performed in the same way as the general source defined in \cref{eq:GreensSoln} (see also \cref{eq:ft_source}). If \cref{eq:sourceToTensor} is substituted into \cref{eq:GreensSoln} and the divergence theorem is applied twice, the double-divergence is transferred from $\mathsfbi{S}$ to the Green's function. The aeroacoustic integral can then be written as
\begin{equation}\label{eq:GreensSolnLighthill}
    p\left(\boldsymbol{x},\omega\right) = \iiint\mathsfbi{S} \left(\boldsymbol{y},\omega\right) \left[\nabla \otimes \nabla G\left(\boldsymbol{x},\boldsymbol{y},\omega\right)\right]\,r_s \diff \theta_s \diff r_s \diff x_s,
\end{equation}
where the symbol $\otimes$ denotes the outer product. The general approach and structure of the HEAR formulation remains the same as was described in \cref{sec:HEARformulation} with $\skew2\mathring{\boldsymbol{p}} = \mathsfbi{R}\skew1\mathring{\boldsymbol{s}}$, but the source term is now analogous to a component of the Lighthill tensor ($\boldsymbol{s}=\boldsymbol{S}_{ij}$). With a Lighthill-based source term, HEAR is performed at a given acoustic wavenumber, one source-tensor component ($S_{xx},S_{xr},S_{rr},...$) and azimuthal wavenumber at a time. The integral $I_{\theta_s}$, which is embedded in the resolvent operator, becomes
\begin{equation}\label{eq:GreensIntegralLighthill}
    I_{\theta_s}\left(\boldsymbol{x},x_s,r_s,k,m\right)=\int_{\theta_s}\nabla \otimes \nabla \left(\frac{\ee ^{\ii \left(m\theta_s+k|\boldsymbol{x} - \boldsymbol{y}|\right)}}{|\boldsymbol{x} - \boldsymbol{y}|}\right) \diff \theta_s.
\end{equation}
In their analyses, \citet{michalke.fuchs1975turbulence} do not consider the double divergence of the source in their azimuthal integral, resulting in azimuthal characterisation of a general equivalent acoustic source, rather than a source constrained to be quadrupolar. By including the double divergence of the source term in its formulation, HEAR can describe a system that is more consistent with Lighthill's acoustic analogy, where information about the quadrupolar nature of the source is now included in the optimisation. Including the double divergence in the HEAR formulation is not simply a modelling assumption, but a restriction of the allowable sources; optimising for the components of the tensors themselves, instead of a general source, is required to physically represent jet noise. Although all components of the stress tensor contribute to the full acoustic field, $T_{xx}$ dominates radiation to shallow polar angles \citep{freund2001noise, cavalieri2012axisymmetric}; since this work concerns downstream radiation, restricting the analysis to $T_{xx}$ ($xx$-component of the source term, $S_{xx}$) is sufficient to capture the dominant features of circular- and elliptical-jet noise. 

\subsection{Parameters used for subsequent HEAR analysis}\label{sec:hear_in}
The HEAR system used in this work is built with the following parameters: the HEAR operator is made with a jet-shaped mask based on $B = \ogmask{}$, and a quadrupolar source term that is captured by transferring the double-divergence of the source to the Green's function. The source grid is constructed using 750 and 150 Chebyshev points \citep{trefethen2000chebyshev} in the axial and radial directions, respectively, spanning $x_s\in[0,30]$ and $r_s\in(0,5]$. A spherical-arc observer similar to \citet{nogueira2017model} is placed at $\varrho_o=100$ consisting of 480 points, with polar angles defined relative to the downstream jet axis, $\varphi_o \in (0\degree,120\degree]$ at $\theta_o=0\degree$. For the subsequent analysis, only azimuthal wavenumbers $m\leq3$ are considered, as higher order modes are less acoustically relevant \citep{cavalieri2012axisymmetric}. HEAR is performed for the frequency range $St\in[0.05,1.6]$. 

The singular values and vectors of the decomposed HEAR operator are found using a truncated SVD, which is estimated using the Arnoldi method \citep{arnoldi1951principle}, where the $N$ largest singular values and their corresponding left and right singular vectors computed. For the results herein, the SVD of the HEAR operator is truncated at $N=100$.

\subsection{Interim summary: azimuthal selectivity and HEAR}\label{sec:int_hearframework}
The HEAR formulation uses the resolvent analysis framework, centred around the free-space Green's function operator, to identify optimal acoustic source structures and their associated radiated sound. In this section, the HEAR methodology was outlined in detail, and its departure from LNS-based resolvent analyses was discussed. HEAR extends the  work of \citet{michalke.fuchs1975turbulence} numerically, enabling the inclusion of axial and radiation integration, without the assumptions required for an analytical solution. Because the HEAR formulation is based on the aeroacoustic integral, it is valid for any source geometry, including non-axisymmetric jets. To analyse jet noise however, the HEAR system must be tailored to capture physically meaningful source behaviour, unlike the similar acoustic resolvent formulations based on the LNS operator. This tailoring is achieved through a masking matrix ($\mathsfbi{B}$) which localises the source to a jet-like region of interest, and a quadrupolar source term that ensures the source is consistent with Lighthill's acoustic analogy. In the next section, the azimuthal structure of an elliptical jet-noise source is examined and the optimal HEAR-based source structures are analysed within this context.

\section{The source: the near-field structure of an elliptical jet}\label{sec:source_structure}
\begin{figure} 
\centering
\includegraphics[]{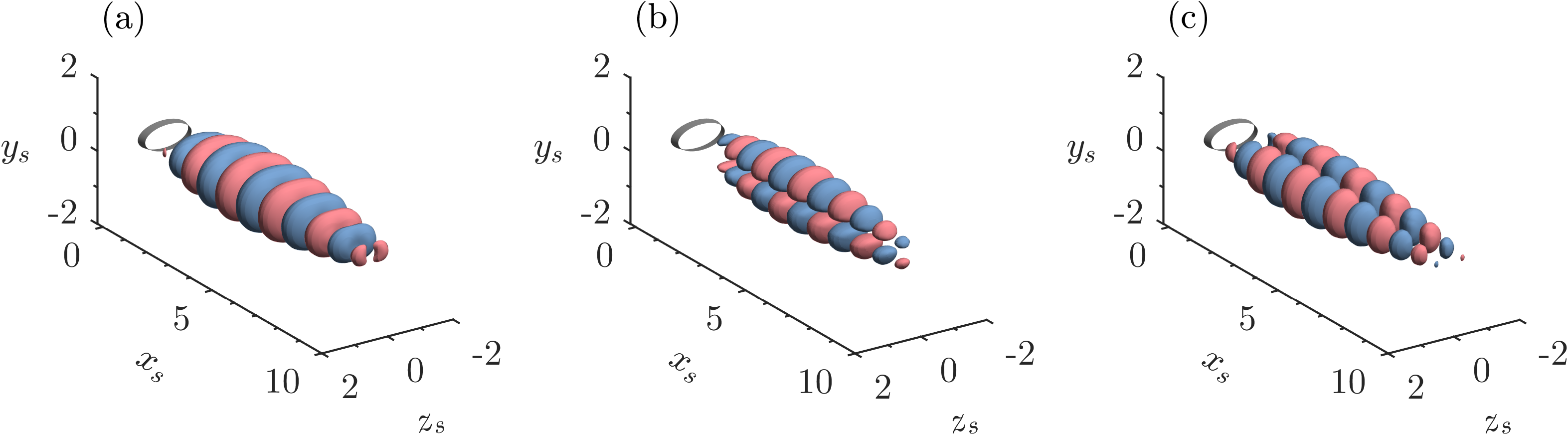}
\caption{Isosurfaces of the real component of the pressure fluctuations for the $M_a=0.7$ elliptical jet associated with the varicose (a), flapping (b), and wagging (c) wavepackets found using OWNS at $St=0.4$. The isosurface levels for each wavepacket are taken at 10\% of their respective maxima.}
\label{fig:pressure_iso}
\end{figure}

Having formulated HEAR, we now examine the shape of aeroacoustic sources in a turbulent elliptical jet and compare them to the sources predicted by HEAR. This is done with the aim of determining whether the acoustic similarities between circular and elliptical jets can be explained by the sources alone. To this end, elliptical wavepackets are modelled using the one-way Navier--Stokes (OWNS) equations with the formulation proposed by \citet{zhu.towne2023recursive}. The OWNS formulation has previously shown success in predicting the coherent structures related to jet-noise production in chevron \citep{nogueira2024wavepackets}, tabbed \citep{amaral2025jetnoise} and elliptical \citep{nogueira2023prediction} jets. The baseflow used in the OWNS computation is obtained from stereo particle-image velocimetry (PIV) measurements of an $\mathrm{AR}=2$ elliptical jet at $M_a=0.7$ and $St=0.4$, as reported in \citet{amaral2023measurements}. Brief details pertaining to the experimental setup and numerical formulation for the OWNS predictions are provided in Appendix \ref{app:OWNS}. For the elliptical jet, the coherent structures computed by the OWNS correspond the varicose, flapping and wagging instabilities \citep{nogueira2023prediction}. The predicted pressure fluctuations are visualised in \cref{fig:pressure_iso} and reveal structures similar to those identified in \citet{nogueira2023prediction}, but they extend much further in the streamwise direction, owing to the larger PIV domain in the present data. 

The flow perturbations predicted by the OWNS calculations are used to construct representative aeroacoustic sources. Their corresponding structures are compared to the optimal source modes identified by HEAR and consequently interpreted in the context of established circular-jet wavepacket literature. The analyses in \cref{sec:azimuthal_ellipse,sec:owns_source} will reveal that the elliptical-jet source contains appreciable non-axisymmetric structure, despite the nearly axisymmetric far-field sound. The source composition alone is therefore insufficient to explain the acoustic field, motivating the subsequent examination of the gains (\cref{sec:res_gains_low_rank}) and response modes (\cref{sec:acoustic_axisymmetry}) of the acoustic propagator.

\subsection{Azimuthal representation of an elliptical jet}\label{sec:azimuthal_ellipse}
The HEAR formulation adopted here represents an arbitrary jet-like source in a cylindrical azimuthal Fourier basis (see \cref{eq:GreensSolnSubbed_m}). Such an expansion is valid for both axisymmetric and non-axisymmetric geometries. For the analysis of elliptical-jet noise, it is necessary to determine how well the structures in an elliptical jet can be projected onto an azimuthal basis. Azimuthal Fourier modes remain a valid basis for any jet geometry, but for an elliptical jet they no longer correspond to independent dynamical modes; the azimuthal asymmetry leads to a coupling of azimuthal modes in the dynamic evolution of the jet. The natural modal basis in elliptic-cylindrical coordinates is instead formed by Mathieu functions \citep{morris1988instability}, where a given Mathieu mode projects onto several azimuthal Fourier modes.

The varicose ($ce_0$) mode is the elliptical analogue of the circular $m=0$ mode, resembling a stretched torus. The flapping ($se_1$) and wagging ($ce_1$) modes are the elliptical analogues of the circular $|m|=1$ modes and represent an oscillatory motion about the jet major and minor axes, respectively. Linear stability theory predicts the flapping mode to be the most hydrodynamically unstable for $\mathrm{AR}>1$, and is expected to remain the most unstable across all frequencies and Mach numbers \citep{morris.bhat1995spatial,suzuki2023analysis,ivelja2024modal}, beyond the near-nozzle region of the jet \citep{sasaki2017highfrequency,nogueira2023prediction}. The wagging instability however, has the greatest acoustic efficiency amongst the $|m|=1$ equivalent modes \citep{suzuki2023analysis}. The acoustic efficiency of a wavepacket is strongly influenced by its phase speed; a high phase speed indicates a more \textit{acoustically-matched} wavepacket \citep{jordan.colonius2013wave,cavalieri2019wavepacket}. To consider the effects of azimuthal variation in an elliptical jet, we must relate the azimuthal Fourier modes associated with the integral solution of Lighthill's equation to the Mathieu modes of an ellipse. The problem comes down to exploring the projection of the Mathieu modes on the Fourier propagator modes. It is in this projection that the acoustic efficiency of the elliptical-jet source mode will be manifest (as far as azimuthal interference is concerned).

\begin{figure}
    \centering
        \includegraphics[]{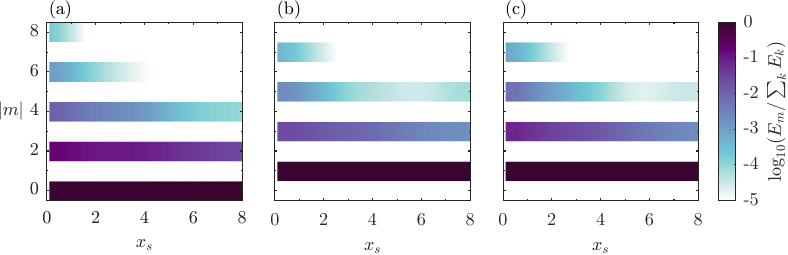}
    \caption{Fractional energy contribution of azimuthal Fourier modes to the OWNS-predicted elliptical-jet pressure fluctuations, at all axial stations. Results are shown for sources associated with the varicose (a), flapping (b) and wagging (c) wavepackets. The mode energy is integrated in the radial direction.}
    \label{fig:wavepacket_fourier_xD}
\end{figure}

The elliptical varicose mode can be represented as an infinite number of even azimuthal Fourier modes---the flapping and wagging modes, on the other hand, are comprised of an infinite combination of odd Fourier modes \citep{morris.bhat1995spatial}. For these elliptical modes, higher-order azimuthal modes contribute more for ellipses with larger aspect-ratios compared to those with minimal eccentricity. To visualise the azimuthal content of an elliptical jet, the pressure fields of the wavepackets predicted by the aforementioned OWNS model (varicose, flapping and wagging wavepackets) are azimuthally Fourier-decomposed, and the azimuthal energy content of each mode is plotted as function of axial position in \cref{fig:wavepacket_fourier_xD}. The energy is computed for an azimuthal-mode conjugate pair as $E_{|m|}=E_{+m}+E_{-m}$. The relative strength of the axisymmetric mode in the varicose wavepacket is evident across the full streamwise extent. Additionally, reduced energy contributions from high-order azimuthal modes are observed beyond the potential core ($x_s\gtrsim4$), where, in a similar OWNS-based elliptical-jet analysis, \citet{nogueira2023prediction} reports that varicose wavepackets circularise. 

\begin{figure}
    \centering
        \includegraphics[]{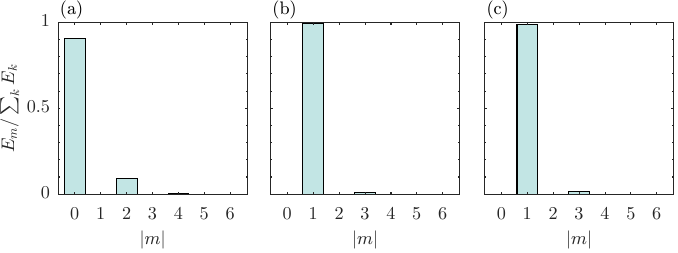}
    \caption{Fractional energy contribution of azimuthal Fourier modes to the OWNS-predicted elliptical-jet pressure fluctuations, at $x_s=4$. Results are shown for pressure fluctuations associated with the varicose (a), flapping (b) and wagging (c) wavepackets. The mode energy is integrated in the radial direction.}
    \label{fig:wavepacket_fourier_int_x}
\end{figure}

\Cref{fig:wavepacket_fourier_int_x} further depicts the relative energy disparity between azimuthal modes, showing the azimuthal energy contribution of the same three wavepackets as \cref{fig:wavepacket_fourier_xD}, but at a single axial position, $x_s=4$, which corresponds to the end of the jet potential core. In this figure, 90\% of the elliptical varicose wavepacket is axisymmetric, and only 10\% of the energy is contained in $|m|=2$. The elliptical flapping and wagging modes are comprised of primarily $|m|=1$ fluctuations and receive marginal contributions from the higher-order odd modes. By construction, the varicose mode contains no contribution from the odd azimuthal modes and the flapping/wagging modes contain no signature of the even modes. These results show that the dominant hydrodynamic instabilities in elliptical jets can be represented by very few low-order cylindrical azimuthal Fourier modes. Next, we examine if the azimuthal content of elliptical-jet noise sources are similarly low-order.

\subsection{Aeroacoustic source modelling for an elliptical jet}\label{sec:owns_source}
\begin{figure}
\centering
\includegraphics[]{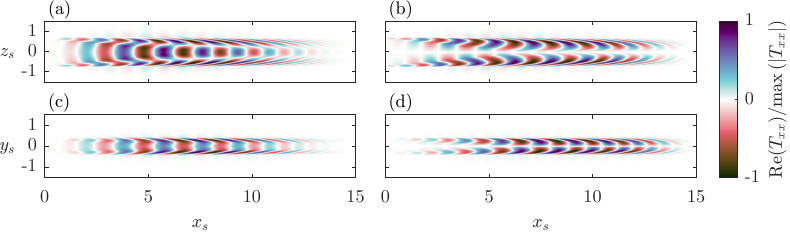}
\caption{Real-valued contours of the OWNS-based linear $T_{xx}$ wavepackets. The top and bottom rows correspond to the major and minor axis of the elliptical jet, respectively. Both planes of the varicose mode (a, c) are shown, but only the dominant planes are shown for the wagging (b) and flapping (d) modes.}
\label{fig:Txx_envelope_taper}
\end{figure}

To analyse the hydrodynamic structures responsible for sound generation in elliptical jets, we investigate the azimuthal mode content of the Lighthill stress tensor. The source term is the linearised $T_{xx}$, resulting in a source matrix $\mathsfbi{S}=\mathsfbi{T_{xx}}$, and is built using the predictions from the elliptical-jet OWNS as $2\bar{\rho}\bar{u}u^{\prime} + \rho^{\prime}\bar{u}^2$, with $\rho$ the density, $u$ the axial velocity; prime symbols denote fluctuations and the overline denotes a temporal mean. To ensure spurious structures are not created at the edges of our source domain as a result of the slow axial decay of $T_{xx}$, Hann windows are applied in the axial and radial directions, tailored for each individual Mathieu mode, following the same methods as \citet{martinez-lera.schram2008correction} and \citet{nogueira2016psebased}. The resulting wavepackets are shown in \cref{fig:Txx_envelope_taper}. One essential feature of the present calculations is that the peak wavepacket amplitudes are well-captured for all cases. The structures decay slowly due to non-modal effects that are usually captured in OWNS \citep{towne2019critical}, and the wavepackets have a large tail. Despite this, the current spatial domain is sufficient for prediction of the large-scale sound-producing structures at $St=0.4$ \citep{schmidt2018spectral}.

\begin{figure}
    \centering
        \includegraphics[]{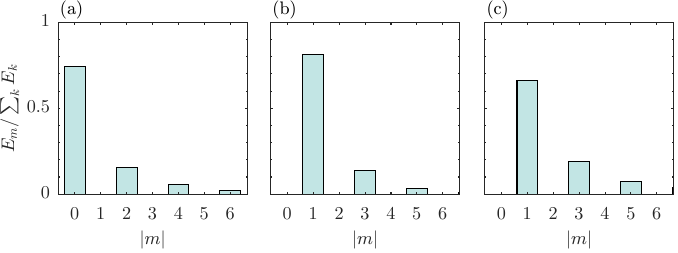}
    \caption{Fractional energy contribution of azimuthal Fourier modes to the three-dimensionally modelled, linear $T_{xx}$ component of the elliptical-jet source. Results are shown for sources associated with the varicose (a),  flapping (b) and wagging (c) wavepackets. The mode energy is computed at $x_s=4$, and integrated in the radial direction.}
    \label{fig:Txx_wavepacket_fourier_int_x}
\end{figure}

The $T_{xx}$ source term is composed of varicose, flapping and wagging wavepacket contributions, which can be mapped to azimuthal modes. The azimuthal wavenumber content of each source is shown in \cref{fig:Txx_wavepacket_fourier_int_x}, where azimuthal inhomogeneity is observed as indicated by non-negligible azimuthal contributions observed up to at least $|m|\leq6$, for all instability modes. Note that the contents of \cref{fig:Txx_wavepacket_fourier_int_x} are calculated at the same station and for a similar wavepacket as \cref{fig:wavepacket_fourier_int_x}, but here the fractional contribution to the $T_{xx}$ source term is considered rather than the pressure fluctuation in the near-field. 

\begin{figure}
    \centering
        \includegraphics[]{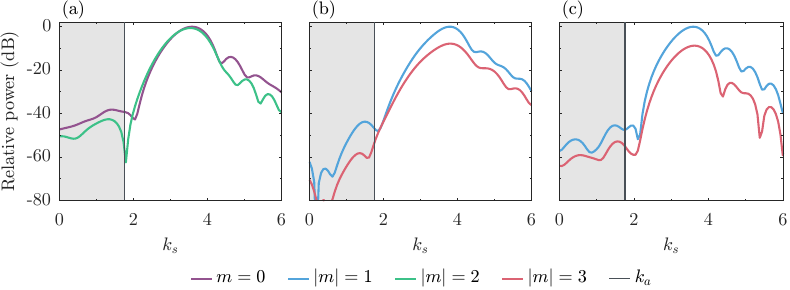}
    \caption{Spatial wavenumber spectra for the azimuthally-decomposed linear $T_{xx}$ component of the elliptical-jet source, at $|m|=[0,1,2,3]$. The shaded region indicates the acoustically-matched portion of the wavepacket. The amplitudes of each line are normalised by the azimuthal mode with the greatest energy contribution. Results are shown for the varicose (a), flapping (b) and wagging (c) wavepackets. The mode energy is integrated in the radial direction.}
    \label{fig:Txx_acoustic_matching}
\end{figure}

The radiative efficiencies of these OWNS-derived sources can be examined by their respective spatial wavenumber spectra, shown in \cref{fig:Txx_acoustic_matching}. These wavepackets are very poorly acoustically matched (note the logarithmic scale): only a fraction of the wavepacket energy at each azimuthal wavenumber has supersonic convective velocity, meaning that the vast majority of the energy associated with the wavepacket cannot contribute to far-field sound radiation. %

\subsection{Optimal HEAR source structures and acoustic matching}\label{sec:optimal_source}
\begin{figure}
\centering
\includegraphics[]{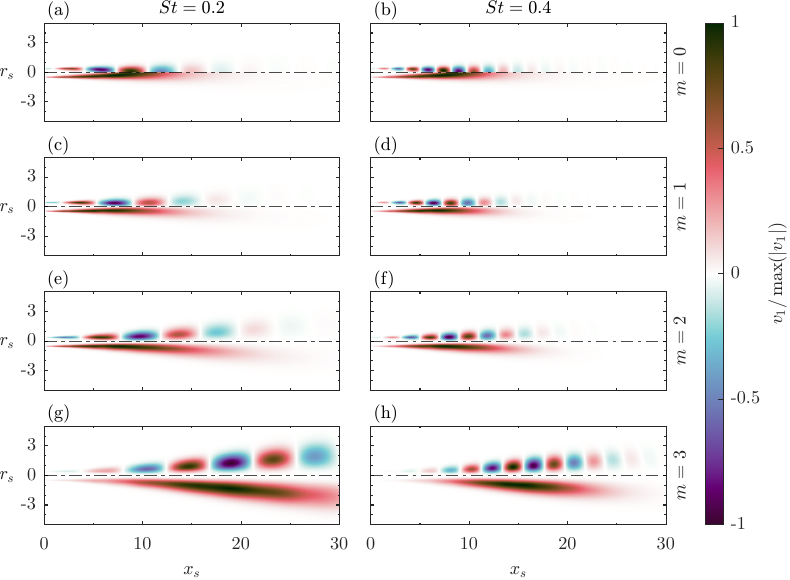}
\caption{Optimal HEAR-source-mode shapes for $m=0$ (a, b), $m=1$ (c, d), $m=2$ (e, f)  and $m=3$ (g, h) at $St=0.2$ (left) and $St=0.4$ (right). The real component of the source is shown in the top half of each sub-figure and the absolute value in the bottom half. The dash-dotted line (\protect\tikz[baseline]{\protect\draw[line width=0.75bp,dash dot] (0,.5ex)--++(0.5,0) ;}) separates the real- and absolute-valued contours.}
\label{fig:res_sources}
\end{figure}

The OWNS-derived $T_{xx}$ distributions provide dynamically modelled aeroacoustic sources for the elliptical jet, whereas the right singular vectors of HEAR identify the source distributions that maximise the prescribed far-field response. Comparing these two sets of structures therefore indicates how closely the dynamically supported elliptical-jet wavepackets align with the acoustically efficient source subspace selected by the propagation operator. The shape of the optimal HEAR-source modes---using the setup outlined in \cref{sec:HEAR}---are shown in \cref{fig:res_sources}, where the real component of the forcing is plotted in the top half of each sub-figure, and the absolute value in the bottom. 

Unsurprisingly, the source-mode shapes in \cref{fig:res_sources} indicate that the most efficient sound source for a jet-shaped source mask is wavelike. Though these optimal waves do not exactly describe the hydrodynamic wavepacket structures known to produce the majority of turbulent-jet noise \citep{cavalieri2019wavepacket}, the waves obtained through HEAR still share some similar structural characteristics. For instance, the spatial support of the HEAR-source waves are reduced as the frequency is increased, consistent with the behaviour of the optimal wavepacket lengths in the semi-empirical model of \citet{hasparyk2024identification}. This reduction is also seen in the SPOD of axisymmetric-jet LES data \citep{sasaki2017highfrequency,schmidt2018spectral}. While this decrease in support is minimal for $m=0$, the higher-order azimuthal modes display this quality more clearly. Though the spatial similarities between the HEAR and OWNS sources may at first glance appear related to the shear-based gradients in the source mask, these results are in fact characteristic of \emph{any} source mask tailored to the jet-noise problem (see Appendix \ref{app:masks}).

\begin{figure}
\centering
\includegraphics[]{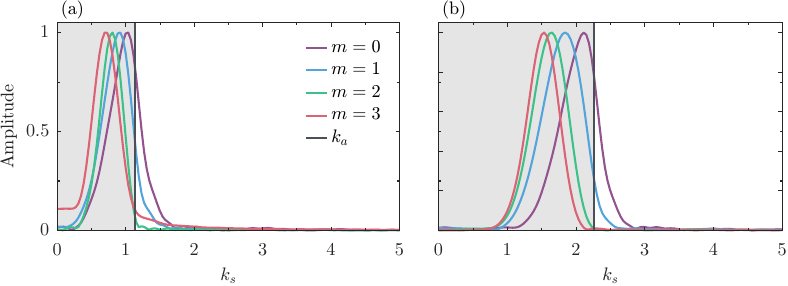}
\caption{Spatial wavenumber spectra for the optimal HEAR-source modes at $m=[0,1,2,3]$, for $St=0.2$ (a) and $St=0.4$ (b). The results are obtained by an axial Fourier transform of the radially-integrated source shape. The shaded region indicates the acoustically-matched portion of the wavepacket. The amplitudes of each line are normalised by their respective maxima.}
\label{fig:res_matching}
\end{figure}

HEAR does not provide physical sources, but tells us what the propagation operator would most amplify. The main difference between the optimal wavepackets obtained from HEAR, and the OWNS results representing the linear jet dynamics, is that the HEAR modes are highly acoustically matched. Since HEAR is seeking the optimal shape of the source, it is unsurprising that it would select wavelike structures that are efficient radiators \citep{karban2023empirical,bugeat2024acoustic,hasparyk2024shape}. The spatial-wavenumber spectra for each azimuthal mode and two frequencies are shown in \cref{fig:res_matching}, where the gray shading indicates wavenumbers that are supersonic, and thus will radiate sound. By comparison, the physical $T_{xx}$ source (\cref{fig:Txx_acoustic_matching}) is far less acoustically matched \citep{cavalieri.agarwal2014coherence,maia2019twopoint}, resulting in less of the wavepacket energy being transferred through the acoustic propagator to the acoustic field as sound. Because only a small portion of the broadband hydrodynamic source lies in the radiative window, the emitted field is shaped predominantly by which structures the propagator admits, rather than by the source's own distribution. In supersonic jets with acoustically-matched hydrodynamic wavepackets, however, the acoustic directivity will be more significantly impacted by the source characteristics \citep{jeun2016inputoutput}. 

\subsection{Interim summary: source structure alone cannot explain the directivity}\label{sec:shape_vs_sound}
It is clear that an elliptical jet's hydrodynamic structure that acts as an acoustic source is not axisymmetric, yet the question remains why this level of asymmetry does not translate to the acoustic field, as was shown in \cref{fig:acoustics}. \Citet{michalke.fuchs1975turbulence} established a direct connection between azimuthal modes of the source, and the azimuthal modes of the acoustic field. For the case of circular jets, this leads to a straightforward link between a dominant $m=0$ mode and an axisymmetric acoustic field. Using the quantities predicted by the elliptical OWNS formulation in \cref{sec:azimuthal_ellipse}, we have shown that the elliptical jet is more complex, with the source containing flapping and wagging modes, which are mostly $|m|=1$, and non-axisymmetric. The optimal HEAR source modes, discussed in \cref{sec:optimal_source}, provide insight regarding the poor acoustic efficiency of the non-axisymmetric components of the elliptical-jet source which were revealed in \cref{sec:owns_source}. Whereas the HEAR modes are highly acoustically matched, only a small portion of the true elliptical-jet source is. Thus, most of the elliptical jet dynamics do not project onto the optimal aeroacoustic-source basis. This is a key result, since the HEAR source modes are solely determined by the acoustic propagator. Therefore, the acoustic field of a turbulent jet cannot be inferred from the energy or geometry of the hydrodynamic source alone. In the next section, we analyse the gains of the propagation operator and show that its low-rank qualities are what enables HEAR to explain the acoustic directivity of a jet.

\section{The propagator: gain separation and the low-rank behaviour of the jet-noise HEAR operator}\label{sec:res_gains_low_rank}
To establish that the propagation operator is the primary determinant of the acoustic field, the optimal HEAR modes must be strongly amplified compared to the suboptimal modes, and the gains should exhibit an azimuthal dependence which favours axisymmetric directivity. Direct quantitative evidence of these conclusions for an arbitrary source cannot be drawn from the theoretical solutions of \citet{michalke.fuchs1975turbulence}, or the source alone. Instead, the HEAR framework is ideally suited to express the effect of the acoustic propagator---the resolvent gains encode the relative acoustic efficiency of a given azimuthal mode, and the response modes highlight the far-field observers which are most affected. In the current section we show the strong azimuthal filtering of the acoustic propagator, before illustrating the far-field radiation in the next section (\cref{sec:acoustic_axisymmetry}). 

\subsection{Gain separation across frequency and azimuthal mode}\label{sec:gain_separation_freq_azim}
\begin{figure}
\centering
\includegraphics[]{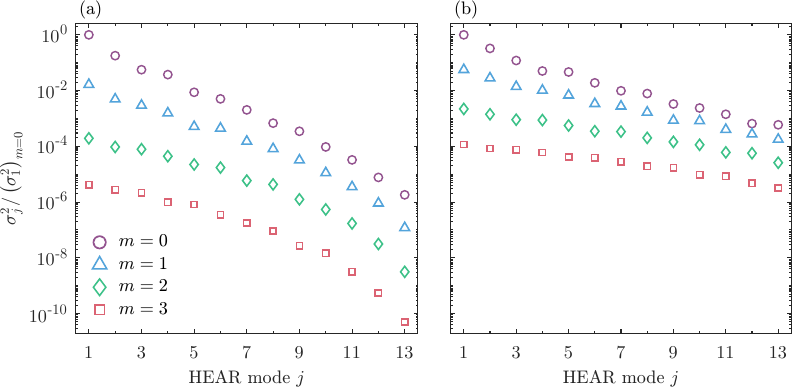}
\caption{HEAR-mode gains for $m=[0,1,2,3]$ at $St=0.2$ (a) and $St=0.4$ (b), normalised by the leading gain for $m=0$.}
\label{fig:res_gains}
\end{figure}

HEAR gain comparisons are shown in \cref{fig:res_gains} for azimuthal wavenumbers $m\leq3$ at $St=0.2$ and $St=0.4$. The gains provide a metric representative of the acoustic efficiency of a given azimuthal mode. A few features stand out from the initial comparison between the gains for both frequencies. First, for $St=0.2$, it is clear that the leading squared-gain associated with axisymmetric disturbances ($m=0$) is roughly two orders of magnitude higher than the squared-gain associated with $m=1$, with a similar decay observed as $m$ increases. This result demonstrates that the inclusion of axial and radial structure does not change one of the fundamental predictions of the analytical work of \citet{michalke.fuchs1975turbulence}: axisymmetric disturbances are the most efficient sound generators, particularly at low frequencies. Furthermore, the gain separation between first and second modes for a given azimuthal wavenumber is around one order of magnitude. The gain separations decrease for $St=0.4$ (both in terms of suboptimal modes for a single $m$ and of the optimal mode for all $m$), suggesting that more modes will be necessary to represent the acoustic field at higher frequencies. 

\begin{figure}
\centering
\includegraphics[]{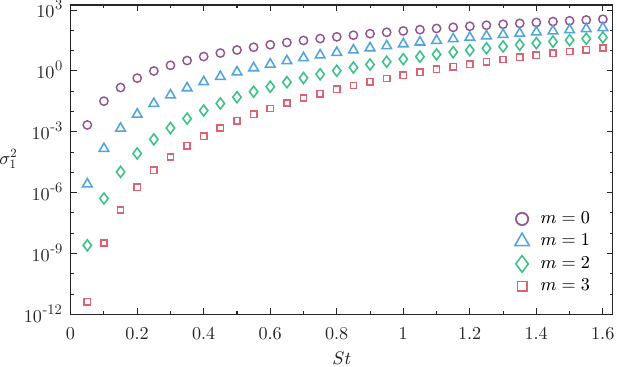}
\caption{Leading HEAR-mode gain as a function of frequency for $m=[0,1,2,3]$.}
\label{fig:res_Stdep}
\end{figure}

The leading HEAR gain is plotted as a function of frequency for $m\leq 3$ in \cref{fig:res_Stdep}. Again, consistent with the analytical results of \citet{michalke.fuchs1975turbulence}, confirmed by the experiments of \citet{cavalieri2012axisymmetric} and \citet{hasparyk2024shape}, the $m=0$ azimuthal mode has the largest gain, followed by $m=1$, $2$ and $3$. As was the case in the study of \citet{michalke.fuchs1975turbulence}, these characteristics are identified without any knowledge or hypothesis regarding the source structure; they are a property of the wave propagation. Moreover, unlike previous theoretical solutions, the HEAR results contain axial and radial interference effects, without imposing functional forms or wavelike ansatz in those dimensions. The magnitude of the gain separation illustrates again the degree to which the shape of jet noise is governed by the propagator (cf. \citet{hasparyk2024shape}). As frequency is increased, the separation between azimuthal modes becomes less pronounced; at $St=0.05$, the $m=0$ wavepacket is approximately four orders of magnitude more efficient than the $m=3$, this difference reduces to roughly an order of magnitude by $St=1.6$. Aligned with the analyses of \citet{michalke.fuchs1975turbulence} and \citet{cavalieri2012axisymmetric}, this decrease in gain separation suggests that high-order azimuthal modes are almost as efficient as the lower-order modes at high frequencies, and that the resulting azimuthal wavenumber content in the acoustic far-field will be richer.

\subsection{The rank of the HEAR operator}\label{sec:HEAR_rank}
As mentioned in \cref{sec:HEAR}, the linear operator that drives acoustic radiation is neutrally stable, and has no strong selection mechanisms. This characteristic presents itself in acoustic-resolvent analyses as a flat gain spectrum, indicative of a high-rank system that cannot be adequately characterised using a small subset of the computed resolvent modes. Consequently, the leading modes in acoustic-resolvent analyses cannot be ascribed any special importance and optimal acoustic-resolvent modes cannot be used alone to examine the structure of an acoustically-efficient sound source. The source and sound characteristics of the acoustic-resolvent system must instead be explored through its forcing and response bases \citep{garnaud2013global,jeun2016inputoutput,karban2023empirical,bugeat2024acoustic}. In this subsection, we will explore the rank characteristics of the HEAR system, and compare the findings to standard acoustic-resolvent analyses. In the process, we will also show under which conditions the HEAR formulation describes a system that exhibits low-rank qualities. We define a low-rank HEAR operator as one with rapid singular-value decay and a gain separation between modes 1 and 2 at least similar to those obtained in the acoustic SPOD data shown later in this section. Demonstrating the low-rank nature of the HEAR formulation will allow for a clearer interpretation of the optimal left and right singular vectors as dominant features of the sound source and far-field pressure response. 

\begin{figure}
\centering
\includegraphics[]{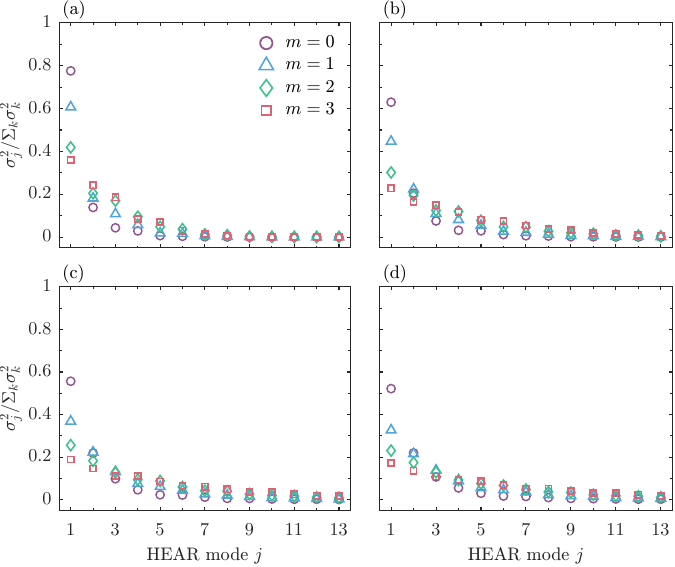}
\caption{HEAR-mode gains for $m=[0,1,2,3]$ at $St=0.2$ (a), $St=0.4$ (b), $St=0.6$ (c), and $St=0.8$ (d). The gains for individual azimuthal modes are normalised by the sum of the first 100 gains.}
\label{fig:res_gains_sq_cumsum}
\end{figure}

The rank of the HEAR operator for a given azimuthal mode is visualised in \cref{fig:res_gains_sq_cumsum}, where each HEAR-mode gain is plotted relative to the sum of all modes; the gains are used as a proxy for the system's energy, supported by the equivalence between SPOD and resolvent analysis demonstrated in \citet{towne2018spectral}. The total energy is approximated by the first 100 HEAR modes, as it is assumed that this number of singular values is sufficient to fully characterise the system. For all frequencies shown in \cref{fig:res_gains_sq_cumsum}, the energy contribution decays substantially with increasing HEAR-mode number; at least 99\% of the system energy is captured in the first 15 HEAR modes when $m\leq1$, and at least 95\% when $m\leq3$. The strongest energy decay in this figure occurs for the axisymmetric mode at $St=0.2$, and the rate of energy decay between the early HEAR modes is seen to decrease with both $m$ and $St$. This frequency dependence on the modal-energy decay is most prominent for $m=0$ and $1$, where a large fraction of the total system energy is captured just in the first HEAR mode.

The rapid mode-energy decay trends in \cref{fig:res_gains_sq_cumsum} are a strong indicator of a low-rank system. In fact, the rapid decay in mode-energy is similar to what is reported in literature when SPOD and resolvent analysis is applied in the hydrodynamic field of subsonic turbulent-jets \citep{schmidt2018spectral,bugeat2024acoustic,hasparyk2024identification}. At this point, it is important to reiterate that the HEAR operator does not explicitly include any hydrodynamic information. Rather, the operator is based on the free-space Helmholtz operator, and is physically constrained to represent a jet-like system (inclusion of the source-term double-divergence, and a source mask). Even without explicit hydrodynamic field quantities, the HEAR system exhibits low-rank behaviour.  

To understand the source of this low-rank behaviour, we define and compare four different HEAR operators, distinguishing between these operators $H$ based on the nature of the source. $H_{x\_}$ specifies an integral with the source double-divergence transferred to the Green's function \cref{eq:GreensSolnLighthill}, while $H_{g\_}$ simply uses a free-space Green's function \cref{eq:GreensSoln}. $H_{\_s}$ specifies the use of the jet-like source mask, while $H_{\_n}$ imposes no mask (equivalent to a uniform mask, $\mathsfbi{B}=\mathsfbi{I}$). The four operators are summarised in \cref{tab:H}. The operator we have been discussing thus far, and which we will use for the remainder of this paper, is $H_{xs}$; we have already shown this operator is low rank.

\begin{figure}
\centering
\includegraphics{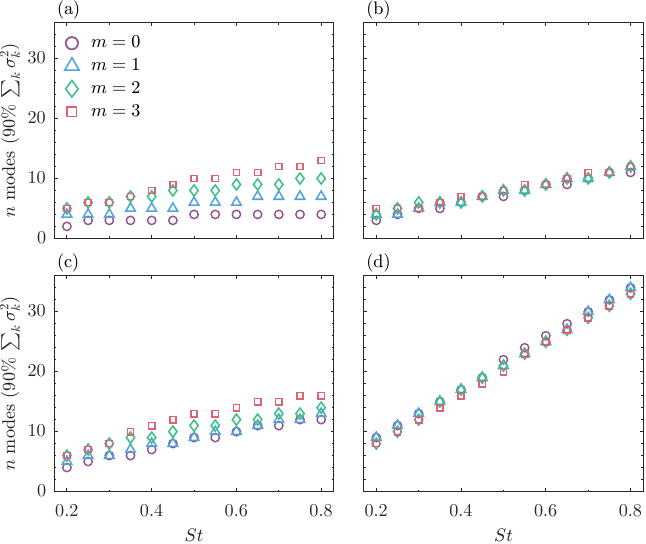}
\caption{The number of HEAR modes required to capture at least 90\% of the total system energy for $m=[0,1,2,3]$ as a function of $St\in[0.2,0.8]$. The data are plotted for four different types of HEAR operators: $H_{xs}$ (a), $H_{xn}$ (b), $H_{gs}$ (c), and $H_{gn}$ (d). These operators are defined in the text, and summarised in \cref{tab:H}.}
\label{fig:res_gains_energy_90_aio}
\end{figure}

\Cref{fig:res_gains_energy_90_aio} shows comparisons between the four HEAR operators (see \cref{tab:H}). The low-rank behaviour of $H_{xs}$ is evident again in \cref{fig:res_gains_energy_90_aio}(a): less than 5 modes are needed to capture 90\% of the energy for the $m=0$ mode across the frequencies considered, and less than 15 for $m=3$, with the rank of the system increasing with azimuthal mode. The removal of the source mask leads to $H_{xn}$ in \cref{fig:res_gains_energy_90_aio}(b), where the system remains fairly low rank at low frequencies; a maximum of 15 modes captures most of the energy at $St=0.8$. However, the rank of the system exhibits no dependence on azimuthal wavenumber; the number of modes required for all azimuthal wavenumbers shown is similar to $H_{xs}$ when $m=3$. Additionally, the $H_{xn}$ system appears to show a direct proportionality between frequency and the required number of modes. 

When the mask is reimposed, and a system that uses only the free-space Green's function is considered, we obtain $H_{gs}$. The results for this operator are shown in \cref{fig:res_gains_energy_90_aio}(c), where the azimuthal dependence of the system returns, albeit with much smaller differences in rank between $m=0$ and $m=3$ as compared to $H_{xs}$. Removing the source mask from $H_{gs}$ leaves us with $H_{gn}$ in \cref{fig:res_gains_energy_90_aio}(d), which dramatically increases the rank of the system: over double the number of modes are required for all $m$---noting the absence of azimuthal dependence on modes required---compared to $m=3$ for the three previous operators. While a jet-like source mask imposes an azimuthal dependence on the rank of the HEAR operator, the rank reduction afforded by the double-divergence is agnostic to azimuthal wavenumber. In sum, while the Helmholtz equation itself is not low rank, the inclusion of the source mask and the double-divergence of the source term in the present formulation provide the selection mechanisms that lead to a low-rank system. 

\begin{table}
  \begin{center}
\def~{\hphantom{0}}
  \begin{tabular}{lcc}
        Operator    &  Aeroacoustic integral            &  Source mask\\[3pt]
        $H_{xs}$    &  \cref{eq:GreensSolnLighthill}    &  \ogmask{}\\
        $H_{xn}$    &  \cref{eq:GreensSolnLighthill}    &  None\\
        $H_{gs}$    &  \cref{eq:GreensSoln}             &  \ogmask{}\\
        $H_{gn}$    &  \cref{eq:GreensSoln}             & None\\
  \end{tabular}
  \caption{The four types of HEAR operators considered in \cref{sec:HEAR_rank}.}
  \label{tab:H}
  \end{center}
\end{table}

\subsection{Comparing HEAR to acoustic resolvent and SPOD}\label{sec:literature_comparison}
\begin{figure}
\centering
\includegraphics[]{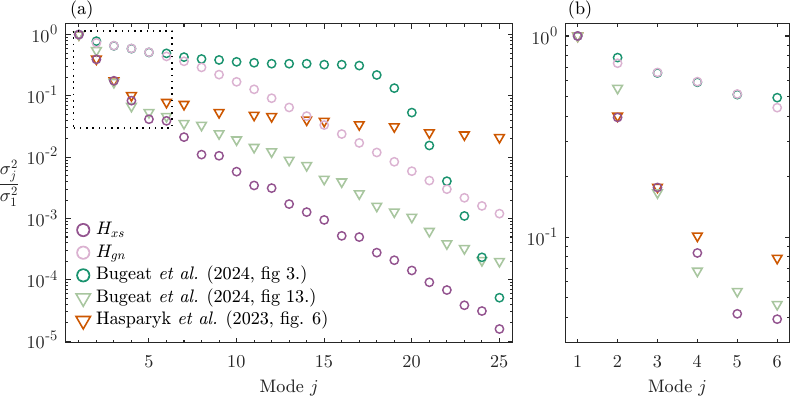}
\caption{HEAR gains for $m=0$ at $St=0.6$, for $H_{xs}$ and $H_{gn}$, compared against the acoustic resolvent and SPOD results from \citet{bugeat2024acoustic}, and the far-field acoustic SPOD results from \citet{hasparyk2023twopoint}. The first 25 modes are shown in (a), where the dotted region marks the zoomed-in view of the first 6 modes shown in (b). The comparison data are obtained through plot digitisation. All gains are normalised by their respective maxima. The resolvent- and SPOD-based data are indicated by circular ($\circ$) and triangular markers ($\triangledown$), respectively.}
\label{fig:gains_comp_lit}
\end{figure}

To contextualise HEAR amongst existing resolvent analyses, we compare $H_{xs}$ and $H_{gn}$ to prior results obtained through both modelling and modal decomposition of acoustic data. \Cref{fig:gains_comp_lit} collates the $m=0$ mode energies at $St=0.6$ from three such data sources at the same Mach number $M_a=0.9$ and plots them against the HEAR results for $H_{xs}$ and $H_{gn}$. Drawn from \citet[figs. 3 and 13]{bugeat2024acoustic} are the predictions of an acoustic resolvent analysis based on an LES-derived mean field, and SPOD of the acoustic near-field of that same simulation; this is the same LES used to define the source mask for the present work. From \citet[fig 6.]{hasparyk2023twopoint}, we reproduce results based on SPOD mode energies of measurements---taken in the same facility that the previous LES is validated against \citep{bres2018importance}---from 18 azimuthally-equispaced microphones placed in the acoustic far-field on an axially-traversing microphone ring. Plotting these data together, parallels between the different types of analyses can be readily drawn. \citet[fig. 3]{bugeat2024acoustic} displays minimal gain separation for the first 18 acoustic-resolvent modes, a trend almost perfectly matched by the results of $H_{gn}$; the acoustic-resolvent gains decay rapidly after this point, whereas $H_{gn}$ does not. The SPOD mode energies based on both the near-field and far-field acoustic data exhibit exponential decay for the first 4 to 5 modes, and this trend is replicated remarkably well by HEAR through $H_{xs}$. Beyond the fourth mode, the mode energies of each dataset do not remain similar; the HEAR energies decay the fastest between the four sets of data shown in \cref{fig:gains_comp_lit}. 

Made evident by its flat gain spectrum and correspondingly high-rank system, the acoustic-resolvent formulation does not contain the same level of filtering that the HEAR formulation can achieve. The acoustic-resolvent formulation exhibits weak filtering provided by the free-space Green's function, implicit in the Navier--Stokes equations. Much of these filtering characteristics are captured above through the analysis of $H_{gn}$, along with the gain spectra alignment observed in \cref{fig:gains_comp_lit}. Compared to acoustic resolvent, a HEAR system constructed with the $H_{xs}$ operator enables more effective filtering, which is achieved through the jet-noise tailored source mask and the source double-divergence. These filters act as strong selection mechanisms and allow HEAR to effectively capture the low-rank bases of the acoustic field as shown in \cref{fig:gains_comp_lit} for $m=0$. 

\subsection{Implications for elliptical-jet noise radiation}\label{sec:implications_elliptical}
HEAR is able to predict low-rank behaviour of individual azimuthal modes in jet noise. In fact, since the azimuthal Fourier modes form a complete basis, all of the HEAR results in this section are equally valid for both circular and elliptical jets (and jets of any azimuthal geometry). To understand the impact of the gain separation between azimuthal modes on the acoustic field of an elliptical jet, we recall the relationship between azimuthal-Fourier and Mathieu modes, as discussed in \cref{sec:azimuthal_ellipse}. The Mathieu modes are the natural extension of azimuthal modes of an elliptical jet, and are a linear combination of azimuthal-Fourier modes. Therefore, an optimal basis of azimuthal modes can be linked to the Mathieu modes, provided the higher-order azimuthal mode contributions are small---which was shown in \cref{sec:owns_source}. 

Using the relationship between azimuthal-Fourier and Mathieu modes, the azimuthal properties of the acoustic propagator are revisited in the context of elliptical jets. Acoustic propagation primarily transmits $m=0$ structures at low polar angles (\cref{fig:greens_bessel}); the elliptical-jet structures that contain $m=0$ fluctuations, the varicose wavepackets, should therefore dominate the far-field at these low polar angles. By the same argument, the flapping and wagging modes, which consist of primarily $|m|=1$ fluctuations, will be significantly less efficient. This discussion is consistent with the findings of \citet{morris1988instability} and \citet{suzuki2023analysis}, who showed that the varicose mode has the highest acoustic efficiency of the three primary elliptical instabilities. At higher polar angles, asymmetries in the azimuthal directivity will be more apparent, as the azimuthal inhomogeneities in the hydrodynamic source are filtered less effectively by the Green's function (\cref{fig:greens_bessel}).  

\subsection{Interim summary: the importance of the propagator in subsonic jets}
The acoustic efficiency predictions of \citet{morris1988instability} and \citet{suzuki2023analysis} for the elliptical jet, and the analytical circular-jet predictions of \citet{michalke.fuchs1975turbulence} are attainable through the gains described in the HEAR framework. These gains are analogous to propagative efficiency, enabling the gain separation between azimuthal modes, shown in \cref{sec:gain_separation_freq_azim}, to explain the observed axisymmetry in the acoustic field of an elliptical jet. Though there exist significant flapping and wagging instabilities in the elliptical jet, the acoustic propagator is such that the axisymmetric component of the varicose mode is preferentially amplified. \Cref{sec:HEAR_rank} then shows this preferential amplification mechanism is a property of the Green's function for wave propagation, and is independent of the source. The low-rank nature of jet noise is therefore a property of the acoustic propagator. In the case of jet noise, the selection mechanism is, in effect, the jet itself: the source mask and quadrupolar constraint---both merely statements that the source is a turbulent jet---are what render the operator low-rank. Finally, \cref{sec:implications_elliptical} uses the findings of the preceding subsections to justify the assertion that azimuthal selectivity manifests in the acoustic axisymmetry of a non-axisymmetric jet. In the next section the HEAR response modes are analysed, and the consequences of the propagator's azimuthal selectivity are seen in the acoustic far-field. %

\section{The response: using HEAR to predict far-field sound directivity}\label{sec:acoustic_axisymmetry}
Having established the importance of the propagation operator and its azimuthal selectivity, we now connect the optimal amplification to specific far-field directivity patterns. First the directivity characteristics of elliptical jets are outlined, in light of the understanding provided by HEAR analysis. Then, the elliptical $T_{xx}$ sources computed from the OWNS solutions described in \cref{sec:owns_source} are propagated to far-field observers through the aeroacoustic integral for a quadrupolar source in \cref{eq:GreensSolnLighthill}. Finally, the HEAR response modes, corresponding to the sources and gains shown in prior sections, are examined. The insights gained provide a consistent explanation for the counter-intuitive azimuthal directivity in subsonic elliptical-jet noise measurements \citep{proenca.lawrence2022farfield,amaral2023measurements}.

\subsection{Source--propagator prediction of elliptical-jet directivity}\label{sec:elliptical_directivity}
A varicose wavepacket in an elliptical jet produces an almost-entirely axisymmetric far-field sound \citep{suzuki2023analysis}. We explore this phenomenon by looking at both the source and propagator characteristics. Regarding the source, \cref{fig:Txx_wavepacket_fourier_int_x} shows that the azimuthal structure of the varicose wavepacket is predominantly $m=0$, but with non-trivial contributions from the even modes $|m|\gt 2$; $m=0$ contributes to almost 91\% of the pressure fluctuations, while $|m|=2$ constitutes roughly 9\%. The analysis of the propagator in \cref{sec:res_gains_low_rank} showed that the gain separation between $m=0$ and $m=2$ (\cref{fig:res_Stdep}) is at least an order of magnitude in the frequency range $St\in[0.2,0.4]$.%

In contrast, flapping or wagging wavepackets produce a non-axisymmetric far-field acoustic directivity. These wavepackets appear dominantly $|m|=1$ in azimuth (\cref{fig:wavepacket_fourier_xD}), and by construction cannot contain even azimuthal modes (i.e. $m=0$ and $m=2$). Of the azimuthal modes that can exist within the flapping and wagging wavepackets, the HEAR gains in \cref{fig:res_Stdep} show that $|m|=1$ structures will be the most acoustically efficient at all $St$ considered. Consequently, these wavepackets are expected to produce an $|m|=1$ sound field. Typically, $|m|=1$ wavepackets in a circular jet describe helical structures, which appear azimuthally homogeneous in the far-field power spectra of measurements taken over sufficiently large sampling periods. Unlike the circular jet, the instabilities in an elliptical jet are described by elliptical Mathieu modes, and are phase-locked in azimuth. Hence, the primarily $|m|=1$ flapping and wagging instabilities in the elliptical jet have fixed oscillatory motions about a single plane \citep{morris1988instability}. One may therefore expect the acoustic signature of these flapping and wagging wavepackets to peak along the ellipse minor and major axes, respectively. %

\subsection{Far-field propagation of the OWNS wavepackets}\label{sec:owns_propagation}
\begin{figure}
\centering
\includegraphics[]{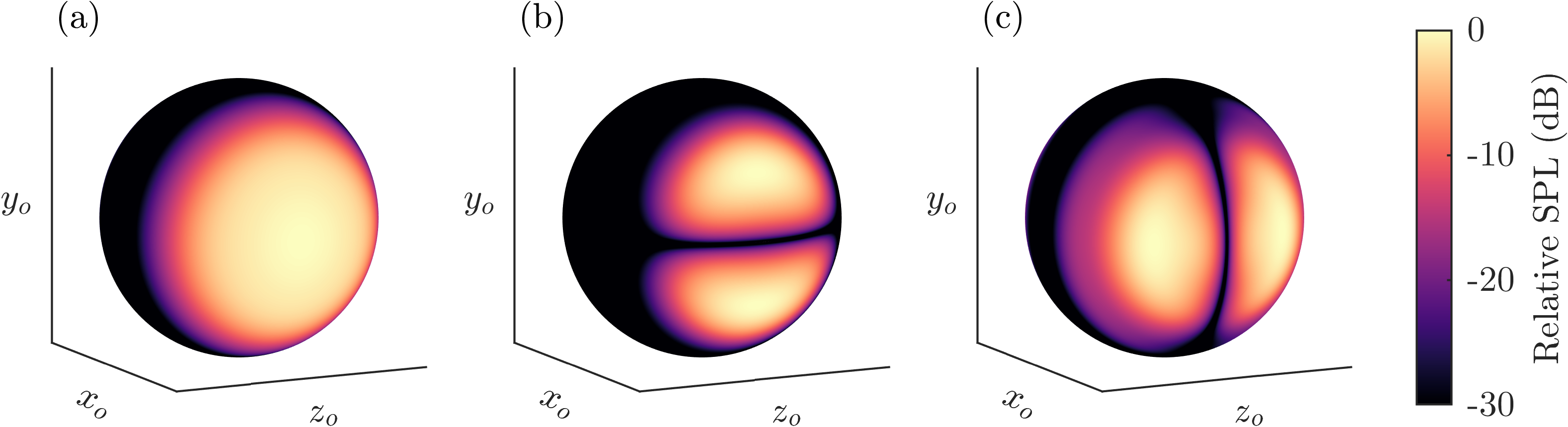}
\caption{Spherical sound directivity for the propagated varicose (a), flapping (b) and wagging (c) wavepackets from the $St=0.4$ elliptical-jet OWNS results. The sound-pressure levels for are normalised by the respective maxima for each wavepacket.}
\label{fig:wavepacket_propagation}
\end{figure}

The far-field acoustic pressure fluctuations are computed using the integral \cref{eq:GreensSolnLighthill} at $St=0.4$ for the varicose, flapping and wagging OWNS $T_{xx}$ wavepackets, and the corresponding sound-pressure levels are shown in \cref{fig:wavepacket_propagation}. As amplitude is a free parameter in linear models such as OWNS, comparisons are not made between the SPLs of individual wavepackets; the present work focuses on the azimuthal content of individual elliptical wavepackets and their associated directivities. All propagated wavepackets show sound fields radiating primarily toward shallow polar angles, consistent with the expected directivity of a $T_{xx}$ source. The varicose mode is maximum in the downstream direction, while the flapping and wagging modes peak at slightly higher polar angles. Each wavepacket exhibits a far-field directivity pattern consistent with those reported by \citet{suzuki2023analysis}.

\begin{figure}
\centering
\includegraphics[]{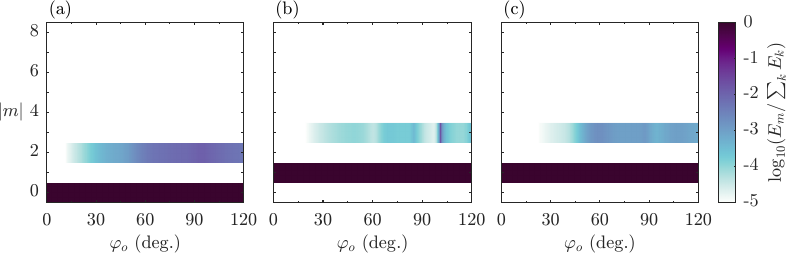}
\caption{Azimuthal Fourier decomposition of the far-field pressure for the propagated varicose (a), flapping (b), and wagging (c) wavepackets. The contour levels correspond to the relative energy of each azimuthal mode, for a given $\varphi_o$.}
\label{fig:wavepacket_propagation_fourier}
\end{figure}

The sound field associated with each wavepacket is azimuthally Fourier-decomposed as a function of $\varphi_o$, and the results are shown in \cref{fig:wavepacket_propagation_fourier}. This decomposition illustrates the combined effect of the elliptical-jet source structure and the filtering of the propagator. At all polar angles, the varicose wavepacket produces sound that is primarily $m=0$ with marginal contributions from $|m|= 2$, and lower still for $|m|= 4$. At $\varphi_o=20\degree$, for example, the sound-field in azimuth is 98\% $m=0$ and only 1.6\% $|m|=2$. The flapping and wagging wavepackets are similarly low-order in terms of azimuthal Fourier-mode content, where the sound-field is predominantly $|m|= 1$. The azimuthal character of the sound produced by these elliptical wavepackets, particularly for the varicose mode, is consistent with experimental observations. Since these far-field results describe the combined azimuthal effects of the source and propagator, comparing these far-field results to the hydrodynamic sources seen in \cref{fig:Txx_wavepacket_fourier_int_x} can isolate the effect of the propagator itself. More than half of the azimuthal energy of each of the three sources lies in the lowest-order azimuthal mode possible ($m=0$ for the varicose and $|m|=1$ for the flapping and wagging modes). The flapping mode exhibits the greatest energy separation between the two most energetic modes, with more than a factor of 5 between them. An energy separation of this scale is, however, trivial compared to the azimuthal-energy content of the far-field sound in \cref{fig:wavepacket_propagation_fourier}, which shows orders-of-magnitude energy separation between the two highest energy azimuthal modes in each source. The difference in near- and far-field azimuthal structure highlights again, that relative to the hydrodynamic source strength, the overwhelming majority of the far-field azimuthal-energy content is dictated by the acoustic propagator's filtering.

\subsection{The optimal HEAR acoustic response}\label{sec:HEARresponse}
\begin{figure}
\centering
\includegraphics[]{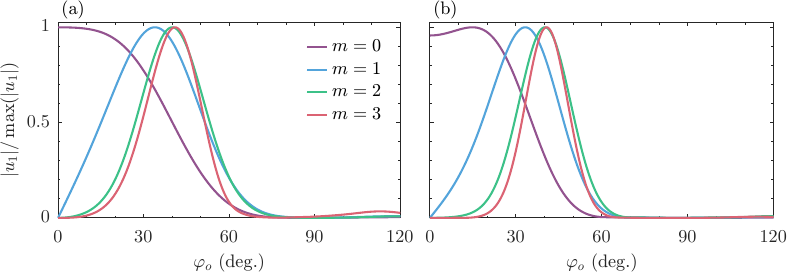}
\caption{Optimal HEAR response modes for $m=[0,1,2,3]$, normalised by their respective maxima in polar angle at $St=0.2$ (a) and $St=0.4$ (b).}
\label{fig:res_pressures}
\end{figure}

\begin{figure}
\centering
\includegraphics[]{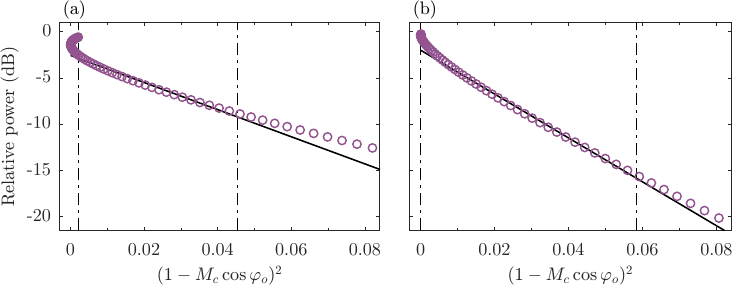}
\caption{Relative power for the optimal HEAR $m=0$ response mode, as a function of $(1-M_c\cos\varphi_o)^2$ for $St=0.2$ (a) and $St=0.4$ (b). The solid line (\protect\tikz[baseline]{\protect\draw[line width=0.75bp,black] (0,.5ex)--++(0.5,0) ;}) indicates exponential decay. Vertical lines (\protect\tikz[baseline]{\protect\draw[line width=0.75bp,dash dot] (0,.5ex)--++(0.5,0) ;}) correspond to $\varphi_o=20\degree$ and $\varphi_o=45\degree$, from left to right.}
\label{fig:res_superdirective}
\end{figure}

The output of any resolvent formulation is an optimal forcing and response mode for each frequency. In HEAR, the optimal forcing takes the form of an optimal acoustic source. This optimal source has an associated polar directivity, given by the optimal response mode, shown in \cref{fig:res_pressures} for $St=0.2$ and $0.4$. The axisymmetric mode peaks at low polar angles, with higher $m$ peaking at higher polar angles, consistent with model and experimental observations \citep{cavalieri2012axisymmetric}. To further highlight the alignment of HEAR's optimal response characteristics with extant literature, the relative power of the optimal $m=0$ response is plotted as a function of $(1-M_c\cos \varphi_o)^2$ in \cref{fig:res_superdirective}, for the same frequencies. The exponential decay in SPL as a function of polar angle, observed in this figure between $\varphi_o = 30\degree$ and $45\degree$, is indicative of superdirectivity \citep{crighton.huerre1990shearlayer,cavalieri2012axisymmetric}. The convective Mach number $M_c$ used for the calculations in this figure is computed using the peak in the axial wavenumber spectrum of the optimal HEAR source presented \cref{fig:res_matching}.

Using the first HEAR output mode, the present results align directly with the findings of \citet{jordan.colonius2013wave}, who highlight the same directivities as \cref{fig:res_pressures} on the basis of Michalke's integral alone. In both approaches, no hydrodynamic field information is explicitly supplied to the system, yet the predicted polar directivities qualitatively match what is radiated by a $T_{xx}$ source generated by an axisymmetric jet. By neglecting the hydrodynamic field, these results highlight the dominance of the acoustic propagator in determining far-field radiation, and suggest that many of the directivity features may be due to the fact that the Green's function acts as a strong filter of the jet system. In the present HEAR formulation, only the downstream (low $\varphi_o$) directivity characteristics are captured effectively; a more complete picture of the phenomenon at high polar angles can only be attained by including the separate analysis of the other directional components of $S_{ij}$ (capturing the geometric qualities of all of Lighthill's tensor components individually). 

\begin{figure}
\centering
\includegraphics[]{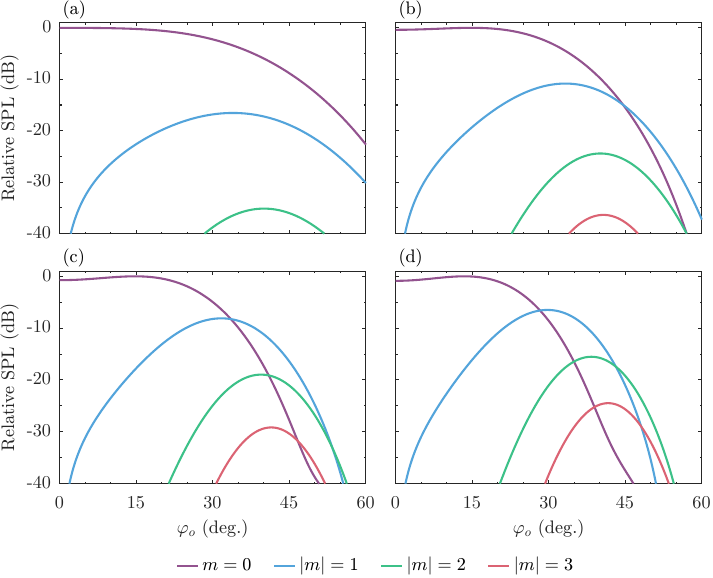}
\caption{HEAR-based sound-pressure levels $(u_1\sigma_1)^2$ for $|m|=[0,1,2,3]$, as a function of polar angle. The data are plotted for $St=0.2$ (a), $St=0.4$ (b), $St=0.6$ (c), $St=0.8$ (d), and the lines in each subplot are normalised by the maxima for $m=0$.}
\label{fig:res_pressuresxgain_lines}
\end{figure}

As shown in \cref{sec:res_gains_low_rank}, the HEAR operator is low-rank when $St\leq 0.8$. Thus, weighting the optimal HEAR response by its associated gain, which describes a polar directivity that accounts for acoustic efficiency, should provide a low-order representation of the acoustic field. This weighted response is shown in \cref{fig:res_pressuresxgain_lines}, for $|m|\leq3$, where the range of polar angles are restricted to focus on downstream radiation. At all frequencies presented, the axisymmetric mode is responsible for a significant portion of the sound pressure closest to the jet axis, with higher-order modes contributing more at higher polar angles. Though they are still substantial, the relative differences in SPL between azimuthal modes decreases at higher frequencies. Even at $St=0.8$, the peak sound pressure for $m=0$ is over 5 dB greater than the peak of $|m|=1$, and nearly 25 dB higher than $|m|=3$. %

The frequency-dependent results in \cref{fig:res_pressuresxgain_lines} can be used in the context of elliptical-jet noise to justify the frequency-based asymmetry observed in experiments around $\varphi_o=45\degree$. For $St\lesssim0.4$, this figure shows that the propagator produces a strong bias towards axisymmetric radiation. This prediction aligns with experimental measurements, which show near-axisymmetric azimuthal directivity at these shallow polar angles and low frequencies \citep{amaral2023measurements,beekman2024acoustic}. For example at $\varphi_o=30\degree$ and $St=0.2$, HEAR indicates that $m=0$ sound is propagated over an order of magnitude more efficiently than $|m|=1$; experimental measurements at the same conditions show a near-uniform azimuthal structure \citep{amaral2023measurements}. Based on the linear analysis of \citet{morris.bhat1995spatial}, and the subsequent experimental findings of \citet{kinzie.mclaughlin1999aeroacoustic} for perfectly-expanded supersonic elliptical jets, the most-energetic coherent structure in a subsonic elliptical jet is likely driven by a flapping instability (see also the elliptical-jet OWNS results of \citet{nogueira2023prediction}). Despite hydrodynamic-field measurements confirming that the primarily $|m|=1$ flapping mode is the most energetic, the largely $m=0$ varicose mode is still highly energetic. The large acoustic-gain disparity between $m=0$ and $|m|=1$ structures at these low polar angles and frequencies (\cref{fig:res_Stdep}), coupled with the small energy disparity between the flapping and varicose modes, results in a sound field comprised of primarily $m=0$ fluctuations---an acoustic field with near-axisymmetric azimuthal directivity.

However, far-field acoustic measurements of elliptical-jet noise show azimuthal asymmetry at higher polar angles and frequencies \citep{proenca.lawrence2022farfield}. Contributions from the $|m|=1$ and even the $|m|=2$ modes become more relevant in the acoustic response at intermediate polar angles ($\varphi_o\approx45\degree$). At these higher frequencies and polar angles, the predominantly $|m|=1$ flapping and wagging source wavepackets are more acoustically efficient than the primarily $m=0$ varicose wavepacket (\cref{fig:res_pressuresxgain_lines}). While the most acoustically-efficient azimuthal modes at these conditions are $|m|=1$ instead of $m=0$, the azimuthal directivity of an $|m|=1$ circular-jet wavepacket still appears axisymmetric. However, when the phase-locked flapping and wagging motions of the elliptical jet are filtered through the same propagator, the net result is azimuthal asymmetry, since the structures being amplified most efficiently are themselves highly directional. Additionally, the varicose wavepacket, which consists of predominantly $m=0$ and $|m|=2$ azimuthal modes, radiates its $|m|=2$ fluctuations with greater efficiency than at low frequency and polar angles. Similar to the $|m|=1$ modes, this increase in acoustic efficiency for $|m|=2$ fluctuations induces greater azimuthal asymmetry in the sound field, enforced by these phase-locked instabilities. Thus, the nature of the propagator as demonstrated through HEAR, combined with the knowledge of the mean-flow-locked flapping and wagging wavepackets present in an elliptical jet, provide a qualitative explanation for the azimuthal directivities observed in experiment: the relative strength of the $m=0$ HEAR-mode gain results in axisymmetric directivity at low $St$ and $\varphi_o$, and the clear azimuthal asymmetries and higher $St$ and $\varphi_o$ are a function of the far smaller gain separation at these conditions.

Though HEAR reproduces many of the trends observed in experimental data, there are clear points of divergence. The HEAR gains for individual azimuthal modes continue to increase as a function of frequency, as is seen in \cref{fig:res_Stdep}. Using these gains to weight the HEAR responses in \cref{fig:res_pressuresxgain_lines} would suggest that SPL would monotonically increase with frequency. In the case of a real turbulent jet, these potential increases in acoustic efficiency are mitigated by an exponential decay in the hydrodynamic-source spectrum \citep{schmidt2018spectral}; while the filtering effect of the propagator is strong, the content of the source is still relevant. Unlike the HEAR results, experimental observations show the downstream acoustic radiation spectra for subsonic circular jets peak in amplitude at $St\approx0.2$ \citep{cavalieri2012axisymmetric}. The HEAR framework, which models the acoustic propagator alone, does not account for the spectral roll-off in sound pressure caused by the hydrodynamic source. Without the hydrodynamic field, the gain-weighted pressure observations in \cref{fig:res_pressuresxgain_lines} therefore highlight the propagative efficiency of individual azimuthal modes as these structures radiate to the far field, uncoupled from the source term.

\begin{figure}
\centering
\includegraphics[]{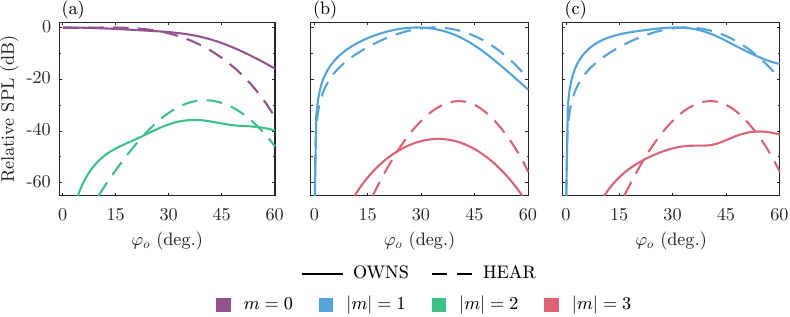}
\caption{Directivity of azimuthally-decomposed far-field pressure for the propagated varicose (a), flapping (b), and wagging (c) wavepackets, for $|m|=[0,1,2,3]$. The SPLs are relative to the maximum $m=0$ amplitude for the varicose mode, and the maximum $|m|=1$ amplitude for the flapping and wagging modes.}
\label{fig:wavepacket_propagation_az}
\end{figure}

As a final demonstration of just how much the shape of jet noise is dictated by the propagator rather than the source, the OWNS-based sound-pressure levels are azimuthally-decomposed and their polar directivities are plotted against the optimal HEAR-based directivities ($u_1\sigma_1$) at the same $k=1.76$ in \cref{fig:wavepacket_propagation_az}. To be clear, a HEAR computation at $St=0.4$ and $M_a=0.7$ is equivalent to a computation at $St=0.31$ and $M_a=0.9$, given the definition of $k$; as long as the source mask is jet-like (see Appendix \ref{app:masks}), the HEAR results are the same for $k=1.76$ made with any valid combination of $St$ and $M_a$. A remarkable qualitative agreement in polar directivity is observed between the HEAR and OWNS results in \cref{fig:wavepacket_propagation_az}: for each wavepacket, the angle associated with the peak SPL is almost equivalent; the $m=0$ peak occurs at $\varphi_o=13\degree$ when predicted by HEAR, whereas the propagated varicose source reveals a peak at $\varphi_o=0\degree$. For the flapping and wagging sources, the $m=1$ portion of their sound fields peak at $\varphi_o=29\degree$ and $31\degree$, respectively, compared to the $\varphi_o=34\degree$ predicted by HEAR. Beyond the peak-radiation angle, the overall shapes for all azimuthal modes are similar between the HEAR and OWNS sound fields. This is despite the fact that the OWNS data relate to an $\mathrm{AR}=2$ elliptical jet, while the HEAR formulation evaluates a system with nothing specified regarding the azimuthal geometry aside from its periodicity. \Cref{fig:wavepacket_propagation_az} essentially answers the question as to why elliptical jets sound like their axisymmetric counterparts: the filtering effect of the propagator is so strong that it renders even non-trivial variations in the geometry of the source largely irrelevant.

\subsection{Interim summary: the acoustic axisymmetry of subsonic elliptical jets}
In this section we have examined the far-field azimuthal directivity of a jet-noise radiator through the HEAR lens, which has culminated in an explanation for the observed axisymmetry in elliptical-jet noise measurements. This explanation was ultimately achieved in three ways. First, \cref{sec:elliptical_directivity} coupled the hydrodynamic structure of the elliptical OWNS sources with the propagator efficiency---described by the HEAR gains---to predict the structure of the radiated sound. The same OWNS-based sources were then propagated to the acoustic far-field in \cref{sec:owns_propagation}, and the resulting azimuthal structures were azimuthally decomposed. Those decompositions highlighted the near-axisymmetric far-field sound of the varicose wavepacket along with the azimuthal asymmetry of the flapping and wagging wavepackets. This asymmetry is owed to the phase-locked, primarily $|m|=1$ structure of their driving instabilities. Finally, the optimal HEAR response modes were analysed in \cref{sec:HEARresponse}, where it was shown just how well the HEAR framework can predict the shape of the far-field sound of an elliptical jet. These responses were shown to qualitatively match the directivities observed in experiments and the dependence of these azimuthal structures on $St$ and $\varphi_o$ were shown, with the gains, to explain the azimuthal characteristics of elliptical-jet noise. To close out the analysis, the predictive strength of HEAR was showcased in \cref{fig:wavepacket_propagation_az}, where the azimuthally decomposed, OWNS-based far-field SPL was plotted against the HEAR-based SPL for the same azimuthal modes, and remarkable agreement was seen between the datasets.

\section{Conclusions}\label{sec:conclusions}
Motivated by the somewhat counter-intuitive symmetries observed in elliptical-jet noise, we use a novel form of  the resolvent analysis framework termed HEAR to interrogate how axial, radial and azimuthal interference dictates the shape of far-field jet noise. Taking inspiration from the work of \citet{abreu2019resolvent}, the resolvent operator is built numerically from the Green's function solution of the inhomogeneous Helmholtz equation for an azimuthally-decomposed source. Unlike standard resolvent analyses, which relate turbulent fluctuations to non-linear forcing terms, the HEAR framework links the acoustic source fluctuations to a far-field acoustic response, and does not require explicit hydrodynamic field information in its formulation. To tailor HEAR for jet-noise radiation, two key features are included in the HEAR formulation. The first is a source mask that confines its effective structure to correspond to regions of non-zero velocity fluctuation in a jet. The second is the inclusion of a double-divergence on the source term, rendering quadrupoles as the only permissible acoustic sources.

Applied to the axisymmetric jet HEAR---with a $T_{xx}$-like source-term constraint---reproduces the qualitative source and downstream-dominated observer behaviours captured in experimental data and predicted by extant models. HEAR extends these models through the introduction of optimality via the SVD of the resolvent operator, yielding a low-rank system that provides a direct quantitative measurement of acoustic efficiency. Under a less-restrictive set of assumptions, a core result of the analytical works of \citet{michalke1970wave} and \citet{michalke.fuchs1975turbulence} is preserved: acoustic efficiency drops rapidly as azimuthal-mode number is increased. Further, given the freedom to determine the optimal sound source, the HEAR framework selects acoustically-matched waves that share qualitative azimuthal and frequency-based characteristics with the wavepackets that have previously been identified as responsible for the majority of low polar angle jet-noise radiation \citep{jordan.colonius2013wave,cavalieri2019wavepacket}. To connect this to the symmetry of the elliptical-jet sound field, we demonstrate that the azimuthal structure of the sound-producing wavepackets in an elliptical jet is well captured by only a few low-order azimuthal Fourier modes. Taken together, these two results provide a clear explanation for why subsonic elliptical jets produce axisymmetric directivity patterns, at least at low polar angles.

\begin{bmhead}[Acknowledgements.]
The authors would like to thank Naia Suzuki, Daniel G. Smith, and Dr. Joel L. Weightman for their valuable insights during the analysis of this work. This work was supported by Monash eResearch capabilities including M3 high-performance computing (HPC) and was also undertaken with the assistance of resources from the National Computational Infrastructure (NCI Australia), an NCRIS enabled capability supported by the Australian Government.
\end{bmhead}

\begin{bmhead}[Funding.]
D.E.-M. was supported by the Australian Research Council (ARC) through the Discovery Project scheme (DP220103873). D.E.-M. was also supported by the ARC Future Fellowship scheme (FT220100679). P.N. was supported by the ARC Discovery Early-Career Research Award scheme (DE240100933). P.J. was supported by the French government program \bdq{France 2030} (LABEX INTER-564 ACTIFS, reference ANR-11-LABX-0017-01). J.B. and R.S. were supported by the Australian Government Research Training Program (RTP) scholarship.
\end{bmhead}

\begin{bmhead}[Declaration of interests.]
The authors report no conflict of interest.
\end{bmhead}

\begin{appen}
\section{Sensitivity of HEAR to source mask selection}\label{app:masks}
To study the sensitivity of the HEAR results to the choice of source mask, HEAR analysis is performed with the same parameters as used throughout the main body of this work, but with a selection of three different source masks ($\mathsfbi{B}$) aside from the baseline (\ogmask{}). In addition to the baseline mask, another gradient-containing mask was built as $B=\bar{\rho}\bar{u}$ using the same $M_a=0.9$ axisymmetric-jet LES \citep{bres2018importance} to obtain the required flow quantities. Using the $\bar{\rho}\bar{u}$ mask, HEAR by construction (see \cref{eq:rayleigh}) finds optimal bases such that the forcing modes best describe $u^{\prime}$ and the source term $\boldsymbol{s}$ is optimised to represent $\bar{\rho}\bar{u}u^{\prime}$---the most acoustically relevant component in the linearised $T_{xx}$ \citep{freund2001noise}---as a consequence. The remaining two masks are binary (i.e. they have values of either 0 or 1), where the \bsq{Uniform} mask covers the entire source domain ($x_s\in[0,30]$ and $r_s\in(0,5]$) and the other, labelled r10x20, corresponds to a spatial domain of $x_s\in[0,20]$ and $r_s\in(0,1]$. All masks considered in this section are summarised in \cref{tab:hear_masks}, and new masks are shown diagrammatically in \cref{fig:masks_all}.

HEAR is performed using each of the masks and the outputs are compared against each other and briefly discussed in this appendix. These mask comparisons are performed at $St=0.6$ and for brevity only the $m=0$ results are shown. At these conditions, comparisons to the acoustic SPOD in \citet{bugeat2024acoustic} can also be made. Though not shown here, it should be noted that the qualitative behaviours observed for the $m=0$ results were also exhibited for $m=[1,2,3]$.

\begin{table}
  \begin{center}
\def~{\hphantom{0}}
  \begin{tabular}{lccc}
    Source mask             & Radial domain     & Axial domain  & Binary\\
    $\bar{\rho}\bar{u}$     & $(0,1]$           & $[0,20]$      & No\\
    \ogmask{}               & $(0,5]$           & $[0,30]$      & No\\
    Uniform                 & $(0,5]$           & $[0,30]$      & Yes\\
    r10x20                  & $(0,1]$           & $[0,20]$      & Yes\\
  \end{tabular}
  \caption{Summary of the source masks used in the mask sensitivity analysis.}
  \label{tab:hear_masks}
  \end{center}
\end{table}

\begin{figure}
\centering
\includegraphics[]{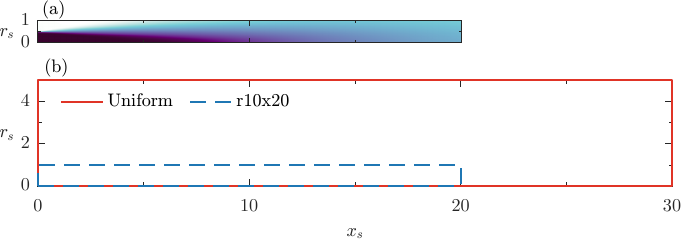}
\caption{Contours of the masks used in the sensitivity analysis, as listed in \cref{tab:hear_masks}. As the $\bar{\rho}\bar{u}$ mask (a) contains regions of non-uniform weighting, it is plotted separately from the binary masks (b). The binary masks are plotted together, where the different coloured bounding boxes indicate the regions of the source mesh that are given unit weighting. The nominal \ogmask{} mask is plotted in \cref{fig:source_mask}.}
\label{fig:masks_all}
\end{figure}

The HEAR gains for each of the cases in \cref{tab:hear_masks} are plotted in \cref{fig:gains_comp_masks} along with the acoustic SPOD of \citet[fig. 13]{bugeat2024acoustic}. While the gain behaviour for each of these masks appear disparate, trends are evident based on their spatial extents. In order to be considered low-rank for the purposes of this work, the first and second HEAR gains must be separated by a large margin. From the discussion in \cref{sec:res_gains_low_rank}, a low-rank HEAR system is expected have a gain separation between modes 1 and 2 at least similar to the gain separation observed in the acoustic SPOD data. Only the baseline, $\bar{\rho}\bar{u}$ and r10x20 masks satisfy this qualitative metric. Hence, a source mask able to capture the low-rank characteristic of jet noise must have an effective axial extent of $x_s\lt 30$ and a small radial extent near $r_s\approx1$. In the baseline mask, there are portions of the axial domain that are non-zero all the way to $x_s=30$. However, the amplitude at larger $x_s$ are negligible in comparison to the earlier axial regions. Clearly, the source mask should prioritise regions of the jet that contain high shear, resulting in a mask that is axially extended, and somewhat radially compact. This type of mask describes a shape similar to a simplified jet-noise source, as described in extant literature \citep{jordan.colonius2013wave,cavalieri2019wavepacket}.

\begin{figure}
\centering
\includegraphics[]{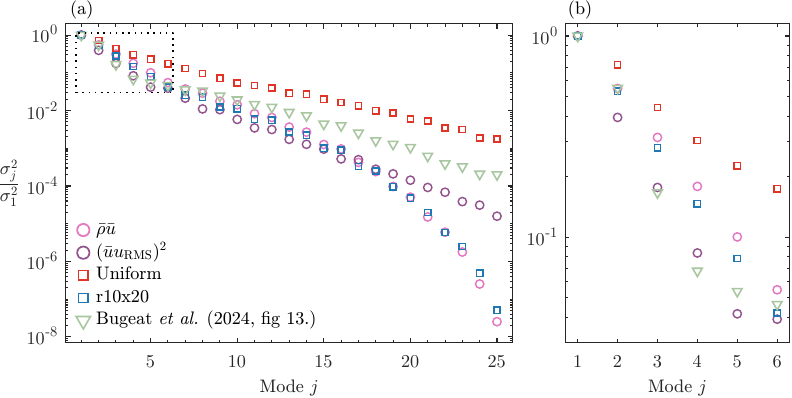}
\caption{Comparison of the gains for the HEAR performed using the source masks listed in \cref{tab:hear_masks} at $m=0$ and $St=0.6$ for the first 25 HEAR modes (a), where the dotted region indicates the zoomed-in view of the first 6 modes (b). Also included in these plots are the digitised acoustic SPOD results of \citet[fig. 13]{bugeat2024acoustic}. Gradient-containing masks are indicated with circular markers while binary masks are indicated with square markers.}
\label{fig:gains_comp_masks}
\end{figure}

The optimal source modes are presented in \cref{fig:sources_comp_masks}, where the same characteristic features as described in \cref{sec:optimal_source} are observed across all cases: wavelike structures are created that oscillate primarily in the axial direction and have similar wavenumbers. To enable optimal far-field radiation, each source fills a substantial portion of the specified regions of importance. Reiterating the discussion in \cref{sec:optimal_source}, we note that the optimal source modes are not associated with specific hydrodynamic structures within a turbulent jet. Rather, they describe the optimal acoustic forcing structure that will radiate sound to the acoustic far-field through the propagator.

\begin{figure}
\centering
\includegraphics[]{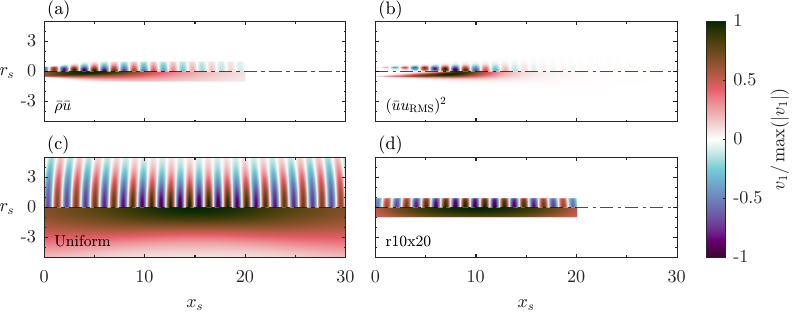}
\caption{The real- and absolute-valued $m=0$ HEAR source modes at $St=0.6$, obtained using the source masks listed in \cref{tab:hear_masks}. The relevant label for each mask is included in the bottom-left corner of each subplot. Note, the true source domain for the $\bar{\rho}\bar{u}$ case is $x_s \times r_s \in (0,1]\times[0,20]$, but the source is plotted over the same domain as the cases for visual cohesion.}
\label{fig:sources_comp_masks}
\end{figure}

Finally, the optimal responses for each case are presented in \cref{fig:responses_comp_masks}. Aside from the uniform mask, the peak $\varphi_o$ for the optimal responses vary by less than 5\degree{}. From this figure, it appears that a greater radial extent in the mask shifts the peak closer to $\varphi_o=0\degree$. Notably, \ogmask{} and $\bar{\rho}\bar{u}$ share the exact same peak. These masks share the common feature of minimal radial extent near $x_s=0$, indicating that peak radiation angles comparable to literature are achievable by simply satisfying this criterion. Thus, a mask applicable to jet noise does not require gradients to achieve a peak polar angle comparable to experimental measurements. The width of each curve is affected by the effective aspect ratio of the mask, where a large aspect ratio in favour of $x_s$ leads to sound that will be highly concentrated around $\varphi_o=0\degree$, while high aspect ratio in $r_s$ results in radiation focused toward higher polar angles.

\begin{figure}
\centering
\includegraphics[]{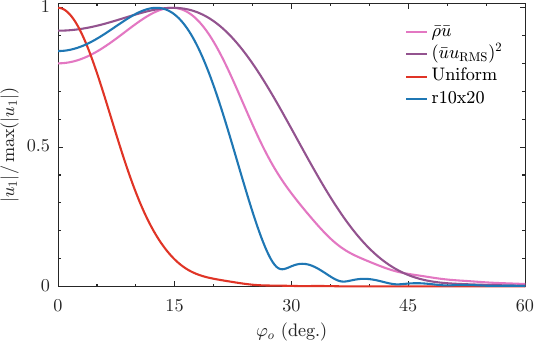}
\caption{The normalised polar directivity for the optimal $m=0$ HEAR response at $St=0.6$, obtained using the source masks listed in \cref{tab:hear_masks}.}
\label{fig:responses_comp_masks}
\end{figure}

In sum, the following observations are made in relation to a jet-noise system:
\begin{enumerate}
    \item For a low-rank HEAR system, the source must be axially extended, with a substantially  smaller radial extent than the axial extent.
    \item Peak radiation angles in the response match jet-noise literature when there is a small radial extent near $x_s=0$.
    \item The width of the response curve is affected by the aspect ratio of the source mask.
\end{enumerate}

From this sensitivity analysis, it is clear that if the mask is chosen to be physically representative of a jet---or regions in which the jet is likely to produce sound---then the general characteristics of the HEAR operator do not change appreciably. Under this condition, the HEAR operator remains low-rank, and the peak response angle is qualitatively consistent with literature. The choice of $B=\ogmask$ is therefore justified for use in analysis pertaining to jet noise, along with the $\bar{\rho}\bar{u}$ and r10x20 masks.

\section{Details of the one-way Navier--Stokes dataset}\label{app:OWNS}
In this section, a brief description of the OWNS formulation is provided, though the reader is referred to \citet{zhu.towne2023recursive} for a more complete description of the method. The reader is also referred to \citet{amaral2023measurements}, for a detailed description of the stereo PIV measurements used to obtain the baseflow required in the OWNS.

The compressible Navier--Stokes equations in cylindrical coordinates are linearised around an input baseflow, and written in operator form as
\begin{equation}
    -\ii  \omega \boldsymbol{q}+\mathsfbi{A}\frac{\mathrm{\partial}\boldsymbol{q}}{\mathrm{\partial} x}-\mathsfbi{L}\boldsymbol{q}=0,
    \label{eqn:NS_eqs}
\end{equation}
where $\boldsymbol{q}$ contains all flow disturbances (specific volume, three velocity components and pressure), $\omega$ is the frequency, and the operators $\mathsfbi{A}$ and $\mathsfbi{L}$ are a function of the baseflow, the spatial derivatives and the Reynolds number. An artificially low Reynolds number of $\Rey=3\times10^4$ was chosen for the analysis to account for turbulent dissipation effects. As in previous elliptical jet calculations \citep{nogueira2023prediction,ivelja2024modal}, an azimuthal Floquet ansatz \citep{lajus2019spatial} was used to reduce the computational cost of the spatial march. All quantities are normalised by the circular-equivalent jet-diameter, the free-stream sound speed and the ambient specific volume. The explicit forms of the operators $\mathsfbi{A}$ and $\mathsfbi{L}$ can be found in \citet{amaral2025jetnoise} and will not be repeated here for brevity. Wavepackets are obtained by spatially marching structures obtained from locally parallel linear stability analysis calculated at a station close to the nozzle-exit plane. Since the Navier--Stokes operators support both downstream- and upstream-travelling waves, an explicit filter was applied to the solution at every spatial step following the approach of \citet{zhu.towne2023recursive}, with $N_\beta=45$ recursion parameters. 

The baseflow for the OWNS was obtained from stereo PIV measurements of an aspect-ratio 2 elliptical jet at Institut Pprime, reported in \citet{amaral2023measurements}. All data were acquired using a LaVision-based hardware, with two Phantom 2640 CMOS cameras equipped with two Tokina AT-X Pro D 100 mm F2.8 Macro lenses, allowing for a resolution of $1024 \times 976$ pixels. Illumination was provided by a Continuum Mesa solid Nd-YAG laser, with 532 nm wavelength. Appropriate seeding was obtained via a combination of atomised glycerine and an Antari Z-1500 aerosol generator, seeded with Algam Lighting FOG-LF-5L. For more details on the experimental set-up, the reader can refer to \citet{amaral2023measurements}. The mean streamwise velocity was calculated from the PIV dataset for the $M_a=0.7$ elliptical jet at 32 different streamwise stations ranging from $x_s=0.03$ to $15$. The resulting mean flows were fitted to the analytical function proposed by \citet{morris.bhat1995spatial}, in line with previous works on stability of elliptical jets \citep{ivelja2024modal}. The resulting coefficients were then fitted using smoothing splines to ensure that the three-dimensional mean flow is slowly varying in the streamwise direction, as expected for this subsonic flow.

\end{appen}\clearpage

\bibliographystyle{jfm}
\bibliography{HEAR_JFM}

\end{document}